%% file: hepmate.tex
\documentclass[11pt,a4paper]{article}

\usepackage[utf8]{inputenc}
\usepackage[T1]{fontenc}
\usepackage{lmodern}
\usepackage[margin=2.5cm]{geometry}
\usepackage{microtype}
\DisableLigatures[-]{encoding=*,family=tt*} 
\usepackage{amsmath,amssymb}
\usepackage{graphicx}
\usepackage{booktabs}
\usepackage{tabularx}
\usepackage{multirow}
\usepackage{enumitem}
\usepackage{xcolor}
\usepackage[numbers,sort&compress]{natbib}
\usepackage{caption}
\usepackage{listings}
\usepackage{tikz}
\usetikzlibrary{arrows.meta,positioning,shapes.geometric,shapes.misc,fit,backgrounds,calc,decorations.pathmorphing}
\usepackage[most]{tcolorbox}
\usepackage[colorlinks=true]{hyperref}
\usepackage{cleveref}
\usepackage{pifont}

\definecolor{hmnavy}{HTML}{14213D}
\definecolor{hmorange}{HTML}{BF540F}
\definecolor{hmorangelight}{HTML}{D9661F}
\definecolor{hmlight}{HTML}{F3F4F6}
\definecolor{hmgrey}{HTML}{6B7280}
\definecolor{hmgreen}{HTML}{1E7A4C}
\definecolor{hmblue}{HTML}{2F5D9E}
\hypersetup{linkcolor=hmblue,citecolor=hmgreen,urlcolor=hmblue}

\colorlet{hmcode}{hmorange}
\newcommand{\code}[1]{\texorpdfstring{{\leavevmode\color{hmcode}\ttfamily #1}}{#1}}
\newcommand{\hm}{\code{HEPmate}}
\newcommand{\cmd}[1]{\texttt{\small #1}}
\newcommand{\Zp}{Z'}

\newcommand{\repo}{\href{https://github.com/hepmate-lab/hepmate}{\texttt{github.com/hepmate-lab/hepmate}}}

\newtcbox{\htool}{on line, arc=3pt, colback=hmorangelight, colframe=hmorangelight, boxrule=0pt,
  boxsep=0pt, left=3pt, right=3pt, top=1.5pt, bottom=1.5pt, fontupper=\sffamily\scriptsize\color{white}}
\newtcbox{\tool}[1][hmnavy]{on line, arc=3pt, colback=#1!8, colframe=#1!55, boxrule=0.4pt,
  boxsep=0pt, left=3pt, right=3pt, top=1.5pt, bottom=1.5pt, fontupper=\sffamily\scriptsize}

\tcbset{hmbase/.style={enhanced, breakable, arc=2pt, boxrule=0pt, left=8pt, right=6pt, top=4pt, bottom=4pt,
  fonttitle=\sffamily\bfseries\footnotesize, attach title to upper, after title={\par\vspace{3pt}}}}

\newtcolorbox{you}{hmbase, colback=hmnavy!5, borderline west={3pt}{0pt}{hmnavy},
  title={\textcolor{hmnavy}{YOU}}}
\newtcolorbox{agent}[1][]{hmbase, colback=hmorange!5, borderline west={3pt}{0pt}{hmorange},
  title={\textcolor{hmorange}{AGENT}}, #1}
\newtcolorbox{reproduce}[1][REPRODUCE]{hmbase, colback=hmlight, borderline west={3pt}{0pt}{hmgrey},
  title={\textcolor{hmgrey}{#1}}, fontupper=\ttfamily\small}
\newtcolorbox{keypoint}[1]{enhanced, arc=3pt, boxrule=0.6pt, colback=hmorange!4, colframe=hmorange,
  fonttitle=\sffamily\bfseries\small\colorlet{hmcode}{white}, title={#1}, left=6pt, right=6pt}

\newtcolorbox{exampleheader}[3]{enhanced, arc=3pt, boxrule=0pt, colback=hmnavy, colupper=white,
  left=8pt, right=8pt, top=5pt, bottom=5pt, fontupper=\sffamily\colorlet{hmcode}{white},
  before upper={\textbf{\large Example #1.}\ \ {\large #2}\hfill{\small #3}\par\smallskip}}

\lstdefinelanguage{yaml}{
  keywords={name,gauge,global,fields,lagrangian,parameters,points,spin,rep,charge,real,coupling,factor,
            electric,sarah,model_name,values,type,kind,gen},
  keywordstyle=\color{hmnavy}\bfseries,
  sensitive=true,
  comment=[l]{\#},
  commentstyle=\color{hmgrey}\itshape,
  morestring=[b]",
  stringstyle=\color{hmorange}
}
\title{\vspace{-1.5cm}\includegraphics[height=1.2cm]{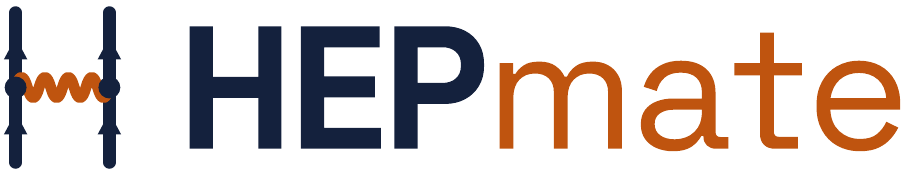}\\[0.6cm]
\textbf{HEPmate: your AI companion for high energy physics}}
\author{Avelino Vicente\\[2mm]
{\small Instituto de F\'isica Corpuscular (CSIC--Universitat de Val\`encia)}\\
{\small and Departament de F\'isica Te\`orica, Universitat de Val\`encia, Spain}\\
{\small \href{mailto:Avelino.Vicente@ific.uv.es}{\texttt{Avelino.Vicente@ific.uv.es}}}}
\date{}

\begin{document}
\maketitle

\begin{abstract}
\noindent
\hm{} is an open-source companion for the phenomenology of models beyond the Standard Model, designed to be
used through an AI agent. After the user asks a question in plain words, the agent (\code{Claude Code}, \code{Codex}, or \hm's own
application with the language model of your choice) writes the model in a short YAML file, decides what to
run, and \hm{} checks the model (anomalies, gauge invariance, completeness of the Lagrangian, scalar potential,
neutrino masses, dark symmetries) and drives \code{SARAH}, \code{SPheno}, \code{micrOMEGAs}, \code{HiggsTools}, \code{$Z'$-explorer}, \code{MadGraph},
\code{Matchete}, \code{DsixTools}, \code{flavio}, \code{smelli}, \code{Sym2Int} and \code{GroupMath} with it. The division of labor is the central idea: the
agent's part is creative and may differ from one session to the next, but everything after it is fully deterministic.
Every number comes from the programs, never from the language model, and every session can end with the list of
commands that reproduces it. We describe the design of \hm, its installation and first steps, four complete
sessions with an agent (scalar singlet dark matter, a vector-like lepton in a global fit, the LHC limits on a
$B-L$ gauge boson and an inconsistent model that the checks stop before anything runs) and the validation of each step against
independent results.
\end{abstract}

\vspace{2mm}
\begin{center}
\begin{tabular}{@{}l@{\quad}l@{}}
\textbf{Code:} & \repo{} (MIT license)\\
\textbf{Documentation:} & \texttt{docs/} in the repository and a PDF manual attached to every release\\
\textbf{Archived code:} & Zenodo, \href{https://doi.org/10.5281/zenodo.25380239}{doi:10.5281/zenodo.25380239} (version 1.0.0)\\
\textbf{Session traces:} & Zenodo, \href{https://doi.org/10.5281/zenodo.25375298}{doi:10.5281/zenodo.25375298}\\
\end{tabular}
\end{center}

\tableofcontents
\newpage

\section{Introduction}
\label{sec:intro}

Testing a new idea beyond the Standard Model (SM) is, to a large extent, a matter of running computer codes. A
model is implemented in \code{SARAH}~\cite{Staub:2013tta,Staub:2010jh}, which writes a spectrum generator for
\code{SPheno}~\cite{Porod:2003um,Porod:2011nf}, with two-loop corrections to the Higgs
masses~\cite{Goodsell:2014bna,Goodsell:2015ira} and the flavor observables of
\code{FlavorKit}~\cite{Porod:2014xia}, model files in the format of \code{CalcHEP}~\cite{Staub:2009bi,Belyaev:2012qa}
for \code{micrOMEGAs}~\cite{Belanger:2018ccd,Belanger:2008sj} and a UFO model~\cite{Degrande:2011ua,Staub:2012pb} for
\code{MadGraph}~\cite{Alwall:2014hca}. The spectrum is then confronted with the Higgs
data through \code{HiggsTools}~\cite{Bahl:2022igd} and, if there is a new gauge boson, with the LHC searches through
\code{$Z'$-explorer}~\cite{Alvarez:2020yim,MartinLozano:2021fxq}. When the new states are heavy, an effective field
theory (EFT) chain takes over: \code{Matchete}~\cite{Fuentes-Martin:2022jrf} integrates them out at one loop onto the
SMEFT in the Warsaw basis~\cite{Grzadkowski:2010es}, \code{DsixTools}~\cite{Celis:2017hod,Fuentes-Martin:2020zaz} or
\code{wilson}~\cite{Aebischer:2018bkb} run the Wilson coefficients down to low energies, with the renormalization group
equations of the SMEFT~\cite{Jenkins:2013zja,Jenkins:2013wua,Alonso:2013hga} and of the low-energy
EFT~\cite{Jenkins:2017dyc} and the matching between the two~\cite{Jenkins:2017jig,Dekens:2019ept},
\code{flavio}~\cite{Straub:2018kue} predicts the observables and \code{smelli}~\cite{Aebischer:2018iyb} builds a global
likelihood. The Wilson coefficients travel between these codes in the WCxf format~\cite{Aebischer:2017ugx}. Group
theory tools such as
\code{Sym2Int}~\cite{Fonseca:2017lem,Fonseca:2019yya} and \code{GroupMath}~\cite{Fonseca:2020vke} list the operators that a
set of symmetries allows.

Each of these programs is excellent at what it does. Chaining them is another matter. They have different input
formats, conventions and versions. Therefore, a model has to be written several times, in several languages and kept
consistent. Many of the pitfalls (a name that clashes with a Fortran variable, a parameter that a program
quietly ignores, a version that changed a default) are learned the hard way and passed on as group lore. For a
student this is a steep entry ramp; for an expert it is time not spent on physics.

Several tools have been written to make the chain easier. A prominent one is
\code{BSMArt}~\cite{Goodsell:2023iac,deSouza:2026jww}, a Python framework for parameter scans of models
implemented in \code{SARAH}. \code{BSMArt} is mature and broad: its second version~\cite{deSouza:2026jww} interfaces
with \code{SPheno}, \code{FlexibleSUSY}, \code{HiggsTools}, \code{micrOMEGAs}, \code{Vevacious++}, \code{flavio}, \code{MadGraph}, \code{SModelS}, \code{MadAnalysis} and several
other codes and offers a rich catalog of scanning algorithms, from Markov chains and nested sampling to active
learning and evolution strategies. Anyone who needs to explore a large parameter space with many constraints
should consider it.

At the same time, large language models (LLMs) have learned to use tools. AI agents, programs in which a language
model plans and executes a task by calling other programs, have arrived in high energy physics. Agents have analyzed
collider data end to end~\cite{Diefenbacher:2025zzn,Gendreau-Distler:2025fsj,%
Moreno:2026mqk,Gao:2026pin}, orchestrated workflows across theory, simulation and
analysis~\cite{Menzo:2025cim,Menzo:2026xat}, driven \code{MadGraph}~\cite{Plehn:2026gxv}, run complete
collider studies from a Lagrangian~\cite{Qiu:2026iby} or from a request in plain
words~\cite{Singh:2026emc} to the final distributions, built BSM models from a description of their new
fields~\cite{Saad:2026pan}, explored particle theory~\cite{Agrawal:2026lvg}, astroparticle
physics~\cite{Lucente:2026kgh} and SMEFT phenomenology~\cite{Guo:2026ifi}, studied gauge coupling
unification and proton decay in grand unified theories~\cite{Saad:2026qmz} and steered parameter
scans~\cite{Xiao:2026gal}. A lesson shared by many of these works is that agents are most useful when they
operate tested, deterministic code and leave an auditable trail, rather than when they produce numbers themselves.
In refs.~\cite{Saad:2026pan,Saad:2026qmz}, for instance, a deterministic backend does all the physics
calculations while the language model takes care of the conversation with the user.

\hm{} takes this lesson as its starting point and builds everything around it. It is a toolbox for BSM
phenomenology that is meant to be used \emph{through an agent}. You describe what you want in plain words. The
agent writes the model in a single YAML file, runs \hm's commands and reads their results, and \hm{} checks the
model and drives the programs listed above. The commands can of course also be typed by hand and everything \hm{}
does can be scripted, but that is not the point: \hm{} is designed so that an agent can use it well and its
documentation, its rules and its outputs are written with an agent as the first reader.

\begin{figure}[t]
\centering
\resizebox{\textwidth}{!}{\input{figures/workflow}}
\caption{The division of labor in \hm. The agent (orange) reads the question, writes the model file and decides
what to run. This part is creative and may change from one session to another. \hm{} and the programs it drives
(navy) are deterministic: they compute every number, keep a record of every run and give the same results for the
same inputs. The answer ends, on request, with the commands that reproduce it.}
\label{fig:workflow}
\end{figure}
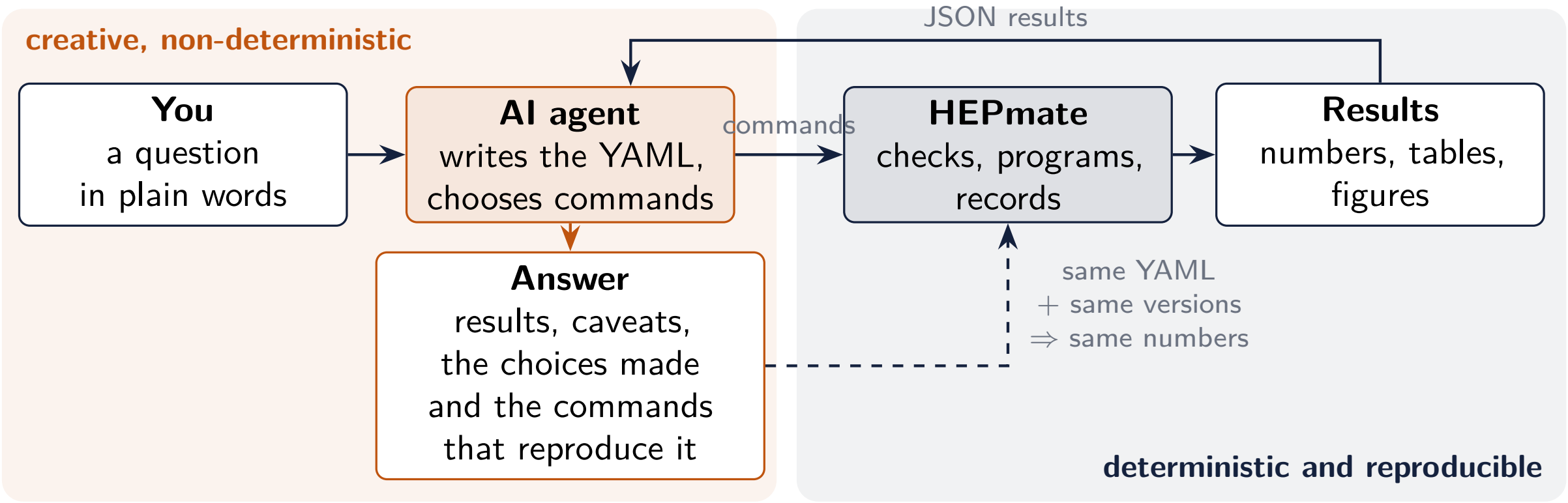

The central design choice is a clean division of labor, summarized in \cref{fig:workflow}:

\begin{keypoint}{The \hm{} principle: a non-deterministic start, a deterministic chain}
The agent's part is creative and \emph{non-deterministic}: it reads your question, chooses conventions, writes the
YAML and decides what to run and two sessions with the same question need not take the same path. Everything after
that is \emph{deterministic}: the checks, the programs and the calculations are \hm's code and the programs
themselves, the language model never produces a number and the same YAML with the same versions gives the same
results.\footnote{For Monte Carlo integrations, such as \code{MadGraph}'s cross sections, ``the same'' means within the
quoted statistical error unless the random seed is fixed. The sampling of \hm's own scans uses a fixed seed.} Every
session can therefore end with a short list of commands that reproduces all its numbers.
\end{keypoint}

\noindent
This makes an AI-assisted result as reproducible as a hand-made one and more transparent: the YAML file, the
commands and the records that \hm{} keeps of every run (inputs, program versions, results) are the complete
provenance of every number.

\hm{} and \code{BSMArt} are therefore complementary rather than competing. \code{BSMArt} is the more mature tool, interfaces with
more codes and offers more sophisticated scans. \hm{}, for its part, is designed around an agent, adds a layer of model checks
before any program runs, writes the \code{SARAH} model itself from the YAML and includes the EFT chain. A user who
prefers configuration files and a large catalog of scanners will feel at home with \code{BSMArt}; a user who prefers to
ask questions in plain words will feel at home with \hm{}.

This paper describes \hm{}~1.0. \Cref{sec:nutshell} explains its design, \cref{sec:install} how to install it and
take the first steps, \cref{sec:examples} shows four complete sessions with an agent and \cref{sec:validation}
summarizes the validation. We close with the limitations and the outlook in \cref{sec:outlook}. Commands and
options are documented in the repository and are only mentioned here when they help to follow an example.

\section{\hm{} in a nutshell}
\label{sec:nutshell}

\subsection{Three actors}

A session with \hm{} involves three actors.

\begin{itemize}[leftmargin=*,itemsep=2pt]
\item \textbf{You}, the physicist, who asks the questions, takes the physics decisions and checks the answers.
\item \textbf{The agent}, a language model with tools. \hm{} works with \code{Claude Code} and \code{Codex}, which read the
  instructions that \hm{} puts in the work folder (\cmd{CLAUDE.md} and \cmd{AGENTS.md}) and ships its own
  application, a local web app that works with any language model that speaks the common OpenAI-compatible
  protocol, in the cloud (Anthropic, OpenAI, Google, Mistral, OpenRouter) or on your own computer (\code{Ollama}, \code{LM Studio}, \code{vLLM}, \code{llama.cpp}).
\item \textbf{\hm{}} itself: the model checks, the drivers of the programs, the records of every run and a few
  utilities, all behind a single command, \cmd{hepmate}, whose every subcommand can answer in JSON for the agent.
\end{itemize}

\subsection{One model, one file}

The model is described once, in a YAML file: its gauge group, its global symmetries, its fields (as left-handed
Weyl fermions and scalars, with their representations and charges), the terms of its Lagrangian (each with the name
of its coupling and an optional numerical factor) and the values of its parameters. Named points can be added for
benchmarks and optional blocks tune what each program receives. \Cref{lst:yaml} shows the file that the agent wrote
in the first example of \cref{sec:examples}. The full format is in \cmd{docs/model-format.md}. Everything else (the
\code{SARAH} model, the \code{SPheno} input, the \code{Matchete} model, the operators for \code{Sym2Int}) is generated from this file, so a
model is written, read and corrected in a single place.

\begin{figure}[t]
\begin{lstlisting}[language=yaml]
name: Scalar singlet dark matter
gauge:
  - {name: SU3c, type: SU, N: 3}
  - {name: SU2L, type: SU, N: 2}
  - {name: U1Y,  type: U1}
global:
  - {name: Z2, kind: Z, n: 2}
fields:            # SM fermions Q, uc, dc, L, ec as in Table 1 (omitted here)
  - {name: H, spin: 0, rep: {SU2L: "2"}, charge: {U1Y: 1/2}, ...}
  - {name: S, spin: 0, real: true, charge: {U1Y: 0}, global: {Z2: 1}}
lagrangian:        # L = -(sum of terms x factor)
  - {coupling: mu_H2,     fields: ["H*", "H"], factor: "-1"}
  - {coupling: mu_S2,     fields: ["S", "S"], factor: "1/2"}
  - {coupling: lambda1,   fields: ["H*", "H", "H*", "H"], factor: "1/2"}
  - {coupling: lambda_HS, fields: ["H*", "H", "S", "S"], factor: "1/2"}
  - {coupling: lambda_S,  fields: ["S", "S", "S", "S"], factor: "1/4"}
  - {coupling: Y_u, fields: ["uc", "Q", "H"], factor: "-1"}      # and Y_d, Y_e
parameters:        # base point: m_S ~ 1 TeV
  lambda1: 0.2536241400158873   # solved for m_h = 125.09 GeV
  lambda_HS: 0.3
  lambda_S: 0.1
  mu_S2: 985726.8468711023      # m_S = 1000 GeV
points:
  resonance: {lambda_HS: 1.0e-3, lambda1: 0.2549414, mu_S2: 3834.6876}   # m_S = 62 GeV
\end{lstlisting}
\caption{The model file of Example~1, written by the agent (shortened: SM fermions, \code{SARAH} names and comments
removed). The comments in the file say where each value comes from.}
\label{lst:yaml}
\end{figure}

\begin{table}[t]
\centering
\small
\caption{Standard Model fields as written in \hm{} (left-handed Weyl fermions; $Q = T_3 + Y$). The examples of
\cref{sec:examples} add new fields to these.}
\label{tab:sm}
\begin{tabular}{@{}lcccc|lcccc@{}}
\toprule
Field & Spin & $SU(3)_c$ & $SU(2)_L$ & $U(1)_Y$ & Field & Spin & $SU(3)_c$ & $SU(2)_L$ & $U(1)_Y$\\
\midrule
$Q$   & 1/2 & $\mathbf 3$       & $\mathbf 2$ & $1/6$  & $L$   & 1/2 & $\mathbf 1$ & $\mathbf 2$ & $-1/2$\\
$u^c$ & 1/2 & $\bar{\mathbf 3}$ & $\mathbf 1$ & $-2/3$ & $e^c$ & 1/2 & $\mathbf 1$ & $\mathbf 1$ & $1$\\
$d^c$ & 1/2 & $\bar{\mathbf 3}$ & $\mathbf 1$ & $1/3$  & $H$   & 0   & $\mathbf 1$ & $\mathbf 2$ & $1/2$\\
\bottomrule
\end{tabular}
\end{table}

\subsection{Checks before anything runs}

Before any program is called, \hm{} checks the model with its own code, in seconds and without external programs:

\begin{itemize}[leftmargin=*,itemsep=1pt]
\item \textbf{anomalies}: $SU(N)^3$, $SU(N)^2\,U(1)$, $U(1)^3$, mixed gravitational and the Witten anomaly of
  $SU(2)$;
\item \textbf{invariance} of every declared term under the gauge and global symmetries, saying what is violated;
\item \textbf{completeness}: the renormalizable operators that the symmetries allow but the Lagrangian lacks,
  including missing independent contractions (cross-checked with \code{Sym2Int} on request);
\item \textbf{accidental and residual symmetries}: global $U(1)$s and discrete factors, the symmetries left after
  symmetry breaking, \emph{dark} symmetries with their stable states and dark-matter candidates;
\item \textbf{lepton and baryon number}: whether they are conserved, which terms break them, the Weinberg operator
  and proton decay operators;
\item \textbf{neutrino masses}: the lowest-order diagrams (tree level, one or two loops) that the declared vertices
  allow, with their couplings and internal fields;
\item \textbf{scalar potential}: boundedness from below, perturbative unitarity, the tree-level $\rho$
  parameter and the one-loop running of the gauge couplings (Landau poles, generated kinetic mixing).
\end{itemize}

\noindent
A model that fails the checks does not reach \code{SARAH}. Example~4 in \cref{sec:examples} shows what the agent does
then. The checks also produce reports: a Markdown summary, a full \LaTeX{} report and a short one for a paper with
the field table and the Lagrangian.

\subsection{The programs}

\begin{figure}[t]
\centering
\resizebox{\textwidth}{!}{\input{figures/tools}}
\caption{The programs that \hm{} drives and where each gets its input. The full theory goes through \code{SARAH} and
\code{SPheno} to \code{micrOMEGAs} (which also reads \code{SARAH}'s CalcHEP files), \code{HiggsTools}, \code{$Z'$-explorer} and \code{MadGraph} (with
\code{SARAH}'s UFO model). The EFT chain starts from the checked YAML: \code{Matchete} matches onto the SMEFT, \code{DsixTools} (or
\code{wilson}) runs and matches onto the low-energy EFT, \code{flavio} predicts the observables and \code{smelli} builds the global
likelihood. \code{Sym2Int} and \code{GroupMath} list the operators allowed by the symmetries. Scans, fits and profiles run the
chain at every point. The agent writes the model file and calls \hm's commands, never the programs
directly.}
\label{fig:tools}
\end{figure}
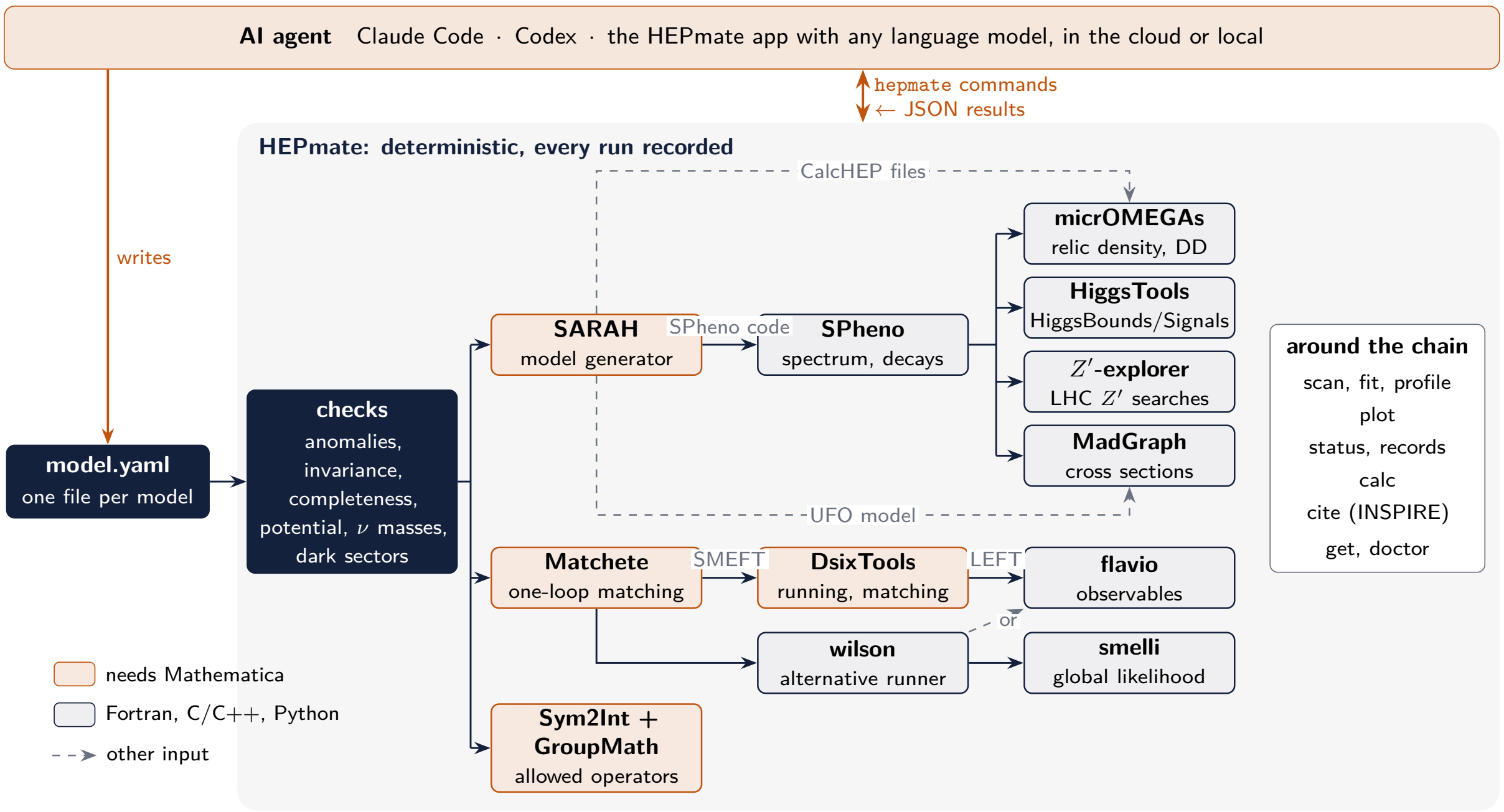

\Cref{fig:tools} shows the programs that \hm{} drives and how they are connected. \hm{} calls them, but it neither
bundles nor modifies them, and each keeps its own license. The work is in what happens around each call:

\begin{itemize}[leftmargin=*,itemsep=1pt]
\item \textbf{\code{SARAH}.} \hm{} writes the \code{SARAH} model from the YAML, including the symmetry breaking, the mixing of
  states, the input of the spectrum generator and the choice of names and runs \code{SARAH} through \code{Wolfram Script}. Many
  details that make a hand-written model fail (Fortran names that differ only in case, names reserved by
  \code{Mathematica} or by \code{SPheno}, real scalars, inert fields, a neutral field without VEV that mixes with one that has a
  VEV) are handled in the generator.
\item \textbf{\code{SPheno}} is compiled and run at the base point and at every named point, with defaults chosen for
  physics (loop-corrected masses and settings that avoid known problems) and a check that the SM inputs are
  reproduced in every spectrum.
\item \textbf{\code{micrOMEGAs}, \code{HiggsTools}, \code{$Z'$-explorer} and \code{MadGraph}} read the spectrum. \hm{} fixes known
  inconsistencies of the generated files (for example, the masses of the heavy quarks in direct detection and the
  annihilation into one virtual $W$ or $Z$ near the Higgs resonance), passes the invisible width of the Higgs to
  \code{HiggsTools} and translates the output of each program into a short summary.
\item \textbf{The EFT chain} translates the YAML into a \code{Matchete} model, matches at one loop, runs with \code{DsixTools}
  (the default) or \code{wilson} and evaluates \code{flavio}'s observables and \code{smelli}'s likelihood, with the SM part subtracted.
\end{itemize}

\noindent
Around the chain, \cmd{scan}, \cmd{fit} and \cmd{profile} explore the parameter space (grids, random, Latin
hypercube and Sobol sampling, refinement, relations between parameters, a parameter solved at every point so that
an observable takes a given value and vetoes from \code{HiggsBounds} and the $\Zp$ searches) and \cmd{plot} draws
figures for papers. \cmd{status} says which results are up to date, \cmd{calc} does the small calculations around a
run (with loop functions and linear algebra, reading numbers straight from the result files), \cmd{cite} gives the
references of the programs used and checks the model's own references on INSPIRE and \cmd{get} downloads a missing
program after showing where it comes from.

\subsection{Rails for the agent}
\label{sec:rails}

A language model is fluent, helpful and sometimes wrong. \hm{} is built so that the agent's mistakes are caught or
made harmless and so that you can always see what it did. These are the rails:

\begin{itemize}[leftmargin=*,itemsep=2pt]
\item \textbf{Rules.} The instructions in the work folder say, among other things, that every physics result must
  come from a \hm{} command, never from the agent's estimate; that measured values and limits come from the
  programs, from you or from a cited source, never from memory; that a failed check stops the work and must be
  explained, with the ways out, before anything else is done; that a result that looks wrong must be reported, not
  worked around; and that auxiliary calculations go through \cmd{hepmate calc}, so that they can be reproduced.
\item \textbf{Skills.} Three short guides (writing a model, analyzing it, scanning and fitting) teach the agent the
  format, the workflow and how to read each result without overstating it.
\item \textbf{Machine-readable output.} Every command can answer in JSON, with stable English messages, so the
  agent reads results rather than scraping text.
\item \textbf{Known limitations.} A registry of 38 known limitations of the programs (for example, the matching of
  two heavy states with nearly, but not exactly, equal masses, or LHC limits for which a program does not include
  the acceptance) is attached to every result they can affect. The agent must report each one, with its
  identifier and must not present a number that a limitation marks as unreliable. Limitations that a program
  fixes in a later version switch themselves off.
\item \textbf{Records.} Every run is recorded with the part of the YAML it used, the versions of the programs and
  its results, so that \cmd{status} knows what is up to date and \hm{} reuses only what is still valid.
\end{itemize}

\subsection{Reproducibility}
\label{sec:reproducibility}

Reproducibility is the property that makes an agent-driven result acceptable in a paper and in \hm{} it follows
from the design rather than from good intentions:

\begin{enumerate}[leftmargin=*,itemsep=2pt]
\item \textbf{The inputs are explicit.} The model and every parameter are in a single YAML file that you can read,
  keep and publish. Values that the agent chose say so in its comments.
\item \textbf{The computation is deterministic.} The checks, the generated files, the program runs and the
  calculations are code and none of them involves the language model. The same YAML with the same program versions
  gives the same numbers. A reference point is recomputed by \cmd{hepmate selftest} and moving to newer versions
  of \code{SARAH}, \code{SPheno} and \code{MadGraph} reproduced the validated numbers (\cref{sec:validation}).
\item \textbf{The provenance is recorded.} Each result is stored with the inputs and versions that produced it.
\item \textbf{The path can be replayed.} At the end of a session the agent can list, in order, the \hm{} commands
  that reproduce its results. In all the sessions of \cref{sec:examples} we asked for this list and it is shown
  there.
\end{enumerate}

\noindent
The non-determinism of the language model is thus confined to the choices, which are visible and can be reviewed,
while the numbers are those of the programs. Two sessions with the same question may take different paths (a
different coupling normalization, a different target mass, a different order of commands), but they cannot produce
different numbers from the same inputs.

\section{Installation and first steps}
\label{sec:install}

\subsection{Installing \hm{}}

\hm{} is installed with one line in a terminal. On Linux and macOS:

\begin{reproduce}[TERMINAL]
\footnotesize curl -LsSf https://raw.githubusercontent.com/hepmate-lab/hepmate/main/install.sh | sh
\end{reproduce}

\noindent
On Windows, \hm{} runs inside WSL, the Linux subsystem of Windows and a similar line in PowerShell installs it.
Nothing needs to be known in advance: the installer brings its own Python (through the \texttt{uv} package
manager, in your home folder and without administrator rights), installs \hm{} in an environment of its own and
asks three questions: the language of the interface (English, Spanish, German, French, Italian, Chinese or Japanese), what you
want to use it with (the \hm{} app, \code{Claude Code}, \code{Codex}, or several of them) and the work folder where your models
and results will be kept. Running the same line again updates \hm{}.

\subsection{The physics programs}

A new work folder starts without physics programs. Three commands take care of them:

\begin{itemize}[leftmargin=*,itemsep=1pt]
\item \cmd{hepmate doctor} says which programs are found, which version each has and what is missing or broken;
\item \cmd{hepmate init} adds installations that you already have;
\item \cmd{hepmate get PROGRAM} downloads and installs one: it lists the versions that the program's site offers,
  says what it will download, from where and to where and asks before doing it.
\end{itemize}

\noindent
\code{Mathematica}, which \code{SARAH}, \code{Matchete}, \code{DsixTools}, \code{Sym2Int} and \code{GroupMath} need, is never downloaded: it requires your
license. Compilers and system libraries are also yours to install. \Cref{tab:versions} lists the versions used in
this paper. \hm{} itself needs no external program for its checks: a work folder without any program can already
check models.

\begin{table}[t]
\centering
\small
\caption{Versions used for the sessions of \cref{sec:examples}, as reported by \cmd{hepmate doctor} in the work
folder of the paper.}
\label{tab:versions}
\begin{tabular}{@{}ll@{\qquad}ll@{}}
\toprule
Program & Version & Program & Version\\
\midrule
\code{Mathematica} & 13.2 & \code{Matchete} & 0.6.1\\
\code{SARAH} & 4.15.5 & \code{DsixTools} & 2.1.1\\
\code{SPheno} & 4.0.8 & \code{flavio}, \code{wilson} & 2.7.1, 2.5.2\\
\code{micrOMEGAs} & 5.3.41 & \code{smelli} & 2.4.3\\
\code{MadGraph5\_aMC@NLO} & 3.8.1 & \code{Sym2Int}, \code{GroupMath} & 2.4, 1.1.3\\
\code{HiggsTools} (HB, HS data) & 1.3.0 (v1.7, v1.1) & Python & 3.12\\
\code{$Z'$-explorer} & 2.0 & \code{Claude Code} & 2.1.348--2.1.352\\
 & & language model & Claude Opus 5.5\\
\bottomrule
\end{tabular}
\end{table}

\subsection{Choosing an agent}

\hm{} prepares the work folder for the agent you chose:

\begin{itemize}[leftmargin=*,itemsep=2pt]
\item \textbf{\code{Claude Code} or \code{Codex}.} Open the agent in the work folder. It finds the instructions
  (\cmd{CLAUDE.md}, \cmd{AGENTS.md}) and the skills there and is ready to work. A status line shows the state of
  the chain. All the sessions of this paper were run this way, with \code{Claude Code} and Claude Opus 5.5. \hm{} has also been tested with \code{Codex} and OpenAI's Sol~6.2 model.
\item \textbf{The \hm{} app.} \cmd{hepmate ui} opens a local web application, with a chat, the jobs that are
  running, the state of the chain, the results, the plots and the model file side by side and the same rules and
  tools as above. It works with cloud models and with local ones, so that nothing has to leave your computer if you
  prefer so. A first-run guide sets up the language model, finds or downloads the programs and copies an example
  model.
\end{itemize}

\noindent
Language models differ a lot in how well they follow rules. \cmd{hepmate aptitude} measures it, the same way for every
model: it gives the model \hm's prompt and tools in a temporary folder and a fixed task (write a model described in
words, make its checks clean and report what the checks say) and grades the result with \hm's code on seven
criteria, including whether every number in the final answer appears in a tool result. Claude Opus 5.5 passed all
seven in under a minute. Small local models run, but follow the rules less reliably and are slow on a laptop without
a GPU. The test tells you before you rely on one.

\subsection{A first session}

Once the agent is open in the work folder, you simply ask. A good first question uses one of the examples that come
with \hm{}:

\begin{you}
Copy the Scotogenic example, run the checks and the chain and tell me the masses of the new states and BR($\mu\to
e\gamma$).
\end{you}

\noindent
The agent copies the model into \cmd{models/}, runs the checks, then \cmd{hepmate all}, which goes through the
chain in the right order and reuses whatever is already up to date and answers from the results in
\cmd{results/}. You can then change the model in words (``make the lightest fermion 500~GeV,'' ``add a second scalar
doublet'') and ask again. \cmd{hepmate status} then tells the agent exactly which steps the change made out of date. Files
that you want to give the agent, or that it makes for you, go in the folder \cmd{exchange/}.

Two habits make sessions reproducible and easy to review. First, ask the agent to list the choices it made that you
did not specify (it is instructed to do so anyway). Second, end the session with
\emph{``List, in order, the \hm{} commands that reproduce these results.''} The answer, together with the model
file, is everything needed to obtain the same numbers again.

\section{\hm{} at work: four sessions with an agent}
\label{sec:examples}

The four examples below are real sessions with \code{Claude Code} and Claude Opus 5.5 in a fresh work folder, run while
preparing this paper. Each started from a short question, typed as shown. The agent wrote the model itself, from the
documentation, without access to the examples that come with \hm{}.\footnote{The examples shipped with \hm{}
include similar models, which were hidden from the work folder of the paper and the traces were checked for any
access to them.} We reproduce the prompts verbatim and the answers
in shortened form. The complete traces, the model files and the results are available on Zenodo,
\href{https://doi.org/10.5281/zenodo.25375298}{doi:10.5281/zenodo.25375298}.\footnote{For each session the record holds the transcript as written by \code{Claude Code} (in JSON lines), the same transcript as a web page in which every command, its full output and every file the agent read or wrote can be unfolded, the plain-text export of \code{Claude Code}, the model file and the results. \code{Claude Code}'s own bookkeeping (account identifiers, its system prompt, copies of the requests) was removed from the transcripts with a script included in the record; the prompts, the messages of the agent and the outputs of the tools are unchanged.} \Cref{tab:examples} summarizes them.

\begin{table}[h]
\centering
\small
\caption{The four sessions. Times are wall-clock times of the whole session, programs included.}
\label{tab:examples}
\begin{tabularx}{\textwidth}{@{}clXc@{}}
\toprule
& Model & What it shows & Time\\
\midrule
1 & Scalar singlet dark matter & \code{micrOMEGAs} and \code{HiggsTools} at two points; parameters solved so that $m_h$ and $m_S$
take given values; a quick scan across the Higgs resonance & 6 min\\
2 & Vector-like charged lepton & mixing with the muon from \code{SPheno}; the EFT chain and \code{smelli}'s global fit; a
cross-check between the full theory and the EFT & 12 min\\
3 & Gauged $B-L$ & LHC $\Zp$ searches with \code{$Z'$-explorer}; a profile of 783 points; a figure for a paper & 29 min\\
4 & Leptons of a fourth generation & the checks find gauge anomalies and the agent stops, explains and asks &
3 min\\
\bottomrule
\end{tabularx}
\end{table}

\subsection{Example 1: scalar singlet dark matter}
\label{sec:ex1}

\begin{exampleheader}{1}{Scalar singlet dark matter}{6 min}
\htool{checks} \htool{SARAH} \htool{SPheno}
\htool{micrOMEGAs} \htool{HiggsTools} \htool{scan}
\htool{calc}
\end{exampleheader}

\begin{you}
I want to look at scalar singlet dark matter: the SM plus a real singlet $S$, odd under a $Z_2$, coupled to the Higgs
through the portal coupling $\lambda_{HS}$. Take $m_S \approx 1$~TeV with $\lambda_{HS} = 0.3$ and also a point near
the Higgs resonance, $m_S \approx 62$~GeV with $\lambda_{HS} = 10^{-3}$. What are the relic density and the direct
detection cross section at both points and what do the Higgs data say?
\end{you}

\noindent
\textbf{The model.} The SM (\cref{tab:sm}) plus a real scalar $S \sim (\mathbf 1, \mathbf 1, 0)$, odd under
$Z_2$~\cite{Silveira:1985rk,McDonald:1993ex,Burgess:2000yq}. The agent wrote the scalar potential as
\begin{equation}
V = -\mu_H^2 |H|^2 + \frac{\lambda_1}{2}|H|^4 + \frac{\mu_S^2}{2} S^2 + \frac{\lambda_{HS}}{2}|H|^2 S^2
  + \frac{\lambda_S}{4} S^4 ,
\qquad m_S^2 = \mu_S^2 + \frac{\lambda_{HS}}{2} v^2 ,
\end{equation}
with the usual Yukawa couplings of the SM and announced the normalization of the portal term, since the question
did not fix it (\cref{lst:yaml} shows the file).

\noindent
\textbf{What the agent did.} It read the documentation, wrote the model and ran the checks (all passed), generated
the \code{SARAH} model and built \code{SPheno}. The first spectra gave $m_h$ of 126.3--126.7~GeV and $m_S$ slightly off the
targets because of the loop corrections. It then used \cmd{hepmate scan} with a \emph{solved} parameter to fix
$\lambda_1$ so that $m_h = 125.09$~GeV~\cite{ATLAS:2015yey}, corrected $\mu_S^2$ with \cmd{hepmate calc} so that $m_S$ is 1000.0 and
62.0~GeV, wrote these values into the model and ran \code{SPheno}, \code{micrOMEGAs} and \code{HiggsTools} at both points. It then quantified the two things that could change the
reading of the numbers: the steepness of the resonance and the normalization of $\lambda_{HS}$.

\begin{agent}
At $m_S = 1$~TeV with $\lambda_{HS} = 0.3$, the relic density comes out at 0.123, but direct detection excludes the
point. At $m_S = 62$~GeV with $\lambda_{HS} = 10^{-3}$, the point passes direct detection but gives only a small relic
density. The Higgs data allow both and barely distinguish them from the SM. [\dots]
\end{agent}

\begin{table}[h]
\centering
\small
\caption{Example 1: the agent's table, checked against the result files.}
\label{tab:ex1}
\begin{tabular}{@{}lcc@{}}
\toprule
& base point & resonance\\
\midrule
$m_S$, $\lambda_{HS}$ & 1000.0~GeV, 0.3 & 62.0~GeV, $10^{-3}$\\
$\Omega h^2$ (\code{micrOMEGAs}) & 0.123 & 0.0085\\
main annihilation channels & $WW$ 49\,\%, $hh$ 25\,\%, $ZZ$ 25\,\% & $b\bar b$ 61\,\%, $WW^*$ 20\,\%, $gg$ 9\,\%\\
$\sigma_{\rm SI}$ proton / neutron [cm$^2$] & $7.90 / 8.06\times10^{-46}$ & $2.22 / 2.26 \times 10^{-48}$\\
$\sigma / $ limit: LZ 2022 (first release)~\cite{LZ:2022lsv} & 2.9 (excluded) & 0.14\\
$\sigma / $ limit: PandaX-4T 2021~\cite{PandaX-4T:2021bab} & 1.6 (excluded) & 0.055\\
$\sigma / $ limit: XENON1T 2018~\cite{XENON:2018voc} & 0.95 & 0.037\\
BR($h \to SS$) & closed & $1.6\times10^{-4}$\\
\code{HiggsBounds} (95\,\% CL) & allowed & allowed\\
\code{HiggsSignals} $\Delta\chi^2$ vs SM & $-0.03$ & $-0.11$\\
\bottomrule
\end{tabular}
\end{table}

\begin{agent}
\textbf{What to watch.} Coupling convention: I used $V \supset \frac12 \lambda_{HS}|H|^2S^2$. If yours has no
$\frac12$, your $\lambda_{HS}$ is twice mine. I ran that case too:

\smallskip
\begin{tabular}{@{}lcc@{}}
Without the $\frac12$ & $\Omega h^2$ & $\sigma_{\rm SI}$ proton (cm$^2$)\\
1~TeV & 0.033 & $3.1\times10^{-45}$\\
62~GeV & 0.0022 & $8.9\times10^{-48}$\\
\end{tabular}

\smallskip
``$\approx 62$~GeV'' is very sensitive: at $\lambda_{HS} = 10^{-3}$, only $\Omega h^2$ changes much with the mass:

\smallskip
\begin{tabular}{@{}lccccc@{}}
$m_S$ (GeV) & 61 & 61.5 & 62 & 62.5 & 63\\
$\Omega h^2$ & 0.023 & 0.015 & 0.0085 & 0.0047 & 10.4\\
\end{tabular}

\smallskip
[\dots] Limits: these are the ones built into \code{micrOMEGAs}, not the newest. LZ later weakened the 2022 curve used here,
while newer searches are stronger. [\dots]

\textbf{Questions for you.} 1. Does your $\lambda_{HS}$ include the $\frac12$? If not, use the second table; I would
then make those the main points. 2. Which observed $\Omega h^2$ should I compare with? I haven't quoted one because the
programs don't supply it. [\dots]
\end{agent}

\noindent
\textbf{What to notice.} Every number in \cref{tab:ex1} is in a result file: the agent read them, it did not
estimate them. It did not quote an observed relic density from memory, but asked for one. It volunteered the
choices it had made (the normalization, $\lambda_S = 0.1$, the target masses), checked the one that matters most
(the normalization, by running both) and warned that the direct-detection limits are those that \code{micrOMEGAs}
carries, assume that $S$ is all the dark matter and are not the newest. The near-zero $\Delta\chi^2$ is what it
should be: $S$ does not mix with the Higgs, all effective Higgs couplings are exactly those of the SM and the
only new effect is the tiny invisible width at the resonance. Asked for the commands, it answered:

\begin{reproduce}
hepmate models/singlet\_dm.yaml\\
hepmate sarah models/singlet\_dm.yaml --run spheno calchep\\
hepmate spheno models/singlet\_dm.yaml --build --run\\
hepmate micromegas models/singlet\_dm.yaml\\
hepmate higgstools models/singlet\_dm.yaml\\
hepmate spheno models/singlet\_dm.yaml --run --point resonance\\
hepmate micromegas models/singlet\_dm.yaml --point resonance\\
hepmate higgstools models/singlet\_dm.yaml --point resonance\\
hepmate scan models/singlet\_dm.yaml --point resonance \textbackslash\\
\hphantom{xx}--from exchange/resonance\_masses.csv \textbackslash\\
\hphantom{xx}--stages spheno,micromegas --label res\_masses
\end{reproduce}

\noindent
together with the commands that solve $\lambda_1$ (with \cmd{--tune}) and run the other normalization and two
remarks: that $\mu_S^2$ had been obtained with \cmd{hepmate calc} from the first trial runs and that those runs had
since been overwritten.

\subsection{Example 2: a vector-like lepton in a global fit}
\label{sec:ex2}

\begin{exampleheader}{2}{A vector-like lepton in a global fit}{12 min}
\htool{checks} \htool{SARAH} \htool{SPheno}
\htool{HiggsTools} \htool{Matchete} \htool{DsixTools}
\htool{flavio} \htool{smelli} \htool{calc}
\end{exampleheader}

\begin{you}
Add a vector-like charged lepton $E \sim (1, 1, -1)$, with $Q = T_3 + Y$ and mass $M_E = 1$~TeV, that mixes with the
muon through a Yukawa coupling $y_E = 0.5$ to the muon doublet and the Higgs; set its couplings to the other lepton
generations to zero. How does it change the couplings of the muon to the $Z$, the $W$ and the Higgs and how does it
compare with the SM in a global fit?
\end{you}

\noindent
\textbf{The model.} The SM plus a vector-like pair of left-handed Weyl fermions $E \sim (\mathbf 1, \mathbf 1, -1)$ and
$E^c \sim (\mathbf 1, \mathbf 1, +1)$~\cite{Langacker:1988ur,delAguila:2008pw}, with
\begin{equation}
-\mathcal L \supset M_E\, E^c E - y_E^{\,i}\, E^c \left(L_i\, H^\dagger\right) + \text{h.c.},
\qquad y_E = (0,\ 0.5,\ 0) .
\end{equation}
The symmetries also allow a mass term $e^c_i E$. The checks listed it as missing and the agent left it out on
purpose: $e^c$ and $E^c$ have the same quantum numbers, so a rotation between them removes it. It also chose a value
for the Higgs quartic coupling, which the question did not give, and said so.

\noindent
\textbf{What the agent did.} It wrote the model, ran the checks and the \cmd{status} of the chain (which listed the
known limitations that apply) and ran the whole chain in the background: \code{SARAH}, \code{SPheno} and
\code{HiggsTools} for the full theory and \code{Matchete}, \code{DsixTools}, \code{flavio} and \code{smelli} for the
EFT. It then computed the change of each coupling twice, from \code{SPheno}'s mixing matrices and from the Wilson
coefficients of \code{Matchete}, with \cmd{hepmate calc} reading the numbers from the result files.

\begin{agent}
Short answer: with $y_E = 0.5$ and $M_E = 1$~TeV, the muon picks up a left-handed admixture of $E$ of
$\sin\theta_L \approx 0.088$. That changes the muon's $Z$, $W$ and Higgs couplings by a few per mille. The global fit
(\code{smelli}) gives $\Delta \log L = -211$ relative to the SM, so this point is strongly disfavoured. [\dots]
Higgs quartic: you gave no value, so I set $\lambda_1 = 0.26$ (with the $\frac12$ convention). \code{SPheno} then gives
$m_h = 126.1$~GeV. Tell me if you want it tuned to 125~GeV.
\end{agent}

\begin{table}[h]
\centering
\small
\caption{Example 2: the couplings of the muon in the full theory (\code{SPheno}) and in the EFT (\code{Matchete},
matching at 1~TeV) and the global fit (\code{smelli}, with \code{flavio} running with \code{DsixTools}), as
reported by the agent. The changes of the couplings were evaluated by the agent with \cmd{hepmate calc} from the
mixing matrices, the Higgs couplings of the spectrum and the Wilson coefficients, with $v = 246.22$~GeV from
$G_\mu$ in the spectrum.}
\label{tab:ex2}
\footnotesize
\begin{tabular}{@{}lll@{}}
\toprule
& \code{SPheno} (mass basis) & SMEFT (\code{Matchete})\\
\midrule
$\sin\theta_L$ ($\mu_L$--$E_L$) & 0.0880 & ---\\
$\sin\theta_R$ & $7.7\times10^{-6}$ (negligible) & ---\\
$W\mu\nu$ coupling / SM & $\cos\theta_L = 0.99612$ & $1 + C_{Hl}^{(3)} v^2 = 0.99623$\\
$Z$: $\delta g_L^\mu$ (SM: $g_L = -\frac12 + s_W^2$) & $+\sin^2\theta_L/2 = +0.00387$ & $-(C_{Hl}^{(1)} + C_{Hl}^{(3)})\,v^2/2 =
+0.00379$\\
$Z$: $g_R^\mu$ & unchanged ($\sin^2\theta_R \approx 6\times10^{-11}$) & $C_{He} \approx -6\times10^{-11}$~GeV$^{-2}$\\
$h\mu\mu$ coupling / SM & 0.99248 & ---\\
\midrule
\multicolumn{3}{@{}l}{\code{smelli}, $\Delta\log L$ relative to the SM: global $-211.3$ ($\Delta\chi^2 = +422.5$ over
641 observables);}\\
\multicolumn{3}{@{}l}{quarks $-119.5$; electroweak precision $-77.6$; charged-current lepton universality $-8.3$;}\\
\multicolumn{3}{@{}l}{leptons $-3.8$; $ee\to WW$ $-2.9$; Higgs $+0.2$; $R(D^{(*)})$ $+0.7$.}\\
\bottomrule
\end{tabular}
\end{table}

\begin{agent}
\code{Matchete} coefficients: $C_{Hl}^{(1)} = -6.29\times10^{-8}$ and $C_{Hl}^{(3)} = -6.22\times10^{-8}$~GeV$^{-2}$
for the muon. They are close to the tree-level value I expect, $-y_E^2/(4M_E^2) = -6.25\times10^{-8}$. That formula is
mine, not a cited reference. [\dots] \code{SPheno} and the EFT agree to about 2\,\% on $\delta g_L$. [\dots] The
observables where the model is most worse than the SM, as pull SM in $\sigma$: superallowed nuclear $\beta$ decays,
$\mathcal Ft(^{26m}\text{Al})$ $+12.3$, $\mathcal Ft(^{14}\text{O})$ $+9.6$, $\mathcal Ft(^{34}\text{Cl})$ $+9.4$
[\dots]; BR($\pi\to e\nu$): $+4.3$; $R_\mu$ ($Z$ width to hadrons over $\mu\mu$): $+8.5$. The model predicts 21.07 against a measured
$20.784 \pm 0.034$. [\dots] My interpretation, not a program output: the $\beta$-decay and $\pi\to e\nu$ entries fit
a shift of the Fermi constant measured in muon decay, which $C_{Hl}^{(3)}$ changes. The $R_\mu$ entry fits the change
in $g_L^\mu$. [\dots] $E$ comes out at 999.3~GeV, just below 1~TeV. \cmd{all} ran \code{smelli} anyway, but in a scan
or fit the default threshold (EFT only above 1~TeV) would give this point no \code{smelli} $\chi^2$.
\end{agent}

\noindent
\textbf{What to notice.} The same physics is computed in two independent ways, the full theory with \code{SPheno}
and the EFT with \code{Matchete} and the agent compared them: the shift of the $Z$ coupling agrees to about 2\,\%
and the Wilson coefficients agree with the tree-level matching $-y_E^2/(4M_E^2)$ to 0.5--0.6\,\%, the size of
the one-loop corrections. It traced the largest $\Delta\chi^2$, in nuclear $\beta$ decays, to the shift of $G_F$, an
effect that is easy to miss, rather than to a direct effect on quarks, and labeled this reading as its own. (The
measurements it quoted are those of \code{flavio}'s database: $R_\mu$ from the LEP and SLD data as in
ref.~\cite{Janot:2019oyi} and the $\mathcal Ft$ values of ref.~\cite{Hardy:2014qxa}.) It reported the known
limitation that applies (\texttt{spheno.zgamma}: \code{SPheno} does not compute $h\to Z\gamma$, so \code{HiggsTools}
uses the SM value) by its identifier, said which numbers are formulas of its own (the coupling shifts and the
tree-level estimate) and which come from a program, volunteered the value it had chosen for $\lambda_1$ and noticed
that $E$, at 999.3~GeV, sits just below the mass above which a scan would use the EFT. The reproduction list:

\begin{reproduce}
hepmate doctor\\
hepmate models/vll\_singlet.yaml\\
hepmate status models/vll\_singlet.yaml\\
hepmate all models/vll\_singlet.yaml --smelli \textbackslash\\
\hphantom{xx}--skip micromegas,madgraph --keep-going\\
hepmate calc \textbackslash\\
\hphantom{xx}"sL = slha\_value(\textquotesingle{}results/VLLmuHM/spheno/SPheno.spc.VLLmuHM\textquotesingle{}, \textquotesingle{}UELMIX\textquotesingle{}, 2, 4)" \textbackslash\\
\hphantom{xx}"dgL\_Z = sL**2/2" [\dots]\\
hepmate cite models/vll\_singlet.yaml
\end{reproduce}

\noindent
A single \cmd{hepmate calc} command evaluates every coupling of \cref{tab:ex2}, reading the mixing matrices, the
Higgs couplings, $G_\mu$ and the Wilson coefficients from the result files, so that no number from a program is
typed by hand.

\subsection{Example 3: LHC limits on a \texorpdfstring{$B-L$}{B-L} gauge boson and a figure for a paper}
\label{sec:ex3}

\begin{exampleheader}{3}{A $B-L$ gauge boson at the LHC}{29 min}
\htool{checks} \htool{SARAH} \htool{SPheno}
\htool{Z'-explorer} \htool{profile} \htool{plot}
\end{exampleheader}

\begin{you}
Gauged $B-L$ with three right-handed neutrinos and a scalar of $B-L$ charge 2 that breaks it and gives them Majorana
masses. Benchmark: $M_{Z'} \approx 4$~TeV, $g_{BL} = 0.3$, $M_N \approx 0.7$, 0.9 and 1.2~TeV. Is it allowed by the LHC
$Z'$ searches? Then make a paper-quality figure of the region allowed by those searches in the $(M_{Z'}, g_{BL})$
plane, keeping the $M_N$ fixed.
\end{you}

\noindent
\textbf{The model.} The gauge group is $SU(3)_c\times SU(2)_L\times U(1)_Y\times
U(1)_{B-L}$~\cite{Davidson:1978pm,Mohapatra:1980qe,Marshak:1979fm}. The agent took the
charges to be $B-L$ itself (\cref{tab:ex3}), so that $M_{Z'} = 2\,g_{BL}\, v_S$ with $\langle S\rangle =
v_S/\sqrt2$ and wrote
\begin{equation}
-\mathcal L \supset Y_\nu\, N\,(L\cdot H) + \tfrac12\, Y_N\, N N S^* + \text{h.c.} + \mu_H^2 |H|^2 + \mu_S^2 |S|^2
 + \tfrac{\lambda}{2}|H|^4 + \tfrac{\lambda_S}{2}|S|^4 + \lambda_{HS}|H|^2|S|^2 ,
\end{equation}
plus the SM Yukawas, with $M_{N_k} = Y_{N_k} v_S/\sqrt2$.

\begin{table}[h]
\centering
\small
\caption{Example 3: $B-L$ charges (the SM charges are those of \cref{tab:sm}; $N$ is the conjugate of the
right-handed neutrino).}
\label{tab:ex3}
\begin{tabular}{@{}lccccccccc@{}}
\toprule
& $Q$ & $u^c$ & $d^c$ & $L$ & $e^c$ & $N$ & $H$ & $S$\\
\midrule
$U(1)_{B-L}$ & $1/3$ & $-1/3$ & $-1/3$ & $-1$ & $1$ & $1$ & 0 & 2\\
$SU(3)_c\times SU(2)_L\times U(1)_Y$ & \multicolumn{5}{c}{as in the SM} & $(\mathbf1,\mathbf1,0)$ & as in the SM &
$(\mathbf1,\mathbf1,0)$\\
\bottomrule
\end{tabular}
\end{table}

\noindent
\textbf{What the agent did.} The checks passed (all anomalies cancel with the three $N$). It ran \code{SARAH}, \code{SPheno} and
\code{$Z'$-explorer} at the benchmark and found it excluded. It noticed that \code{SPheno}'s loop corrections moved $M_{Z'}$
from 4000 to 3837~GeV and switched them off so that $M_{Z'}$ and $M_N$ are the physical masses you asked for,
saying so. After a coarse test profile, it read the documentation and the data of \code{$Z'$-explorer}, chose a grid fine
enough and a range where every point gets a verdict, put the profile in the model file (so that it can be repeated
with one command), ran 783 points with the $M_N$ kept fixed through relations between parameters, drew the figure
with \cmd{hepmate plot} and finally edited the figure script to make it readable.

\begin{agent}
No, your benchmark is excluded. At $M_{Z'} = 4$~TeV and $g_{BL} = 0.3$, the predicted cross section is 7.0 times the
LHC limit in the $\mu\mu$ search and 5.2 times the limit in $ee$ (\code{$Z'$-explorer} 2.0). [\dots] The $Z'$ is narrow
($\Gamma = 71.8$~GeV, $\Gamma/M = 1.8\,\%$), so the narrow-width treatment is valid. To survive the searches, the
benchmark would need one of these:
\begin{itemize}[leftmargin=1.2em,itemsep=0pt,topsep=2pt]
\item Smaller coupling: $g_{BL}$ below about 0.11 at $M_{Z'} = 4$~TeV.
\item Heavier $Z'$: $M_{Z'}$ above about 4.95--5.0~TeV at $g_{BL} = 0.3$.
\end{itemize}
[\dots] The edge of the allowed region is:

\smallskip
\begin{tabular}{@{}lcccccc@{}}
$M_{Z'}$ (TeV) & 1 & 2 & 3 & 4 & 5 & 5.3\\
largest allowed $g_{BL}$ & 0.009 & 0.021 & 0.047 & 0.11 & 0.31 & 0.41\\
\end{tabular}

\smallskip
The $ee$ search sets the edge up to about 2~TeV, and $\mu\mu$ sets it above that. These are my additions, to keep or
drop: the region names, the $M_N$ box, the benchmark label, the solid $S = 1$ line ($S = \sigma/\sigma_{\rm lim}$),
the dashed $S = 0.1$ and 10 lines, and the reworded legend.
\end{agent}

\begin{figure}[t]
\centering
\includegraphics[width=0.62\textwidth]{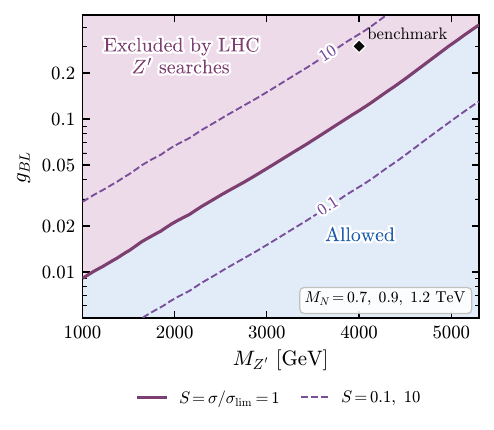}
\caption{Example 3: the region of the $(M_{Z'}, g_{BL})$ plane allowed by the LHC $Z'$ searches in \code{$Z'$-explorer},
with $M_N = 0.7$, 0.9 and 1.2~TeV at every point, as delivered by the agent. $S = \sigma/\sigma_{\rm lim}$ is the
largest ratio of the predicted cross section to the limit among the searches. The data (783 points, the edge
$S=1$ and the lines $S = 0.1$, 10) come from \hm, while the labels, the box, the marker of the benchmark and the styling
were added by the agent, which listed them as its own choices.}
\label{fig:ex3}
\end{figure}

\noindent
\textbf{What to notice.} \Cref{fig:ex3} is the figure as the agent delivered it. On the way, the agent noticed in
its test profile that points without a verdict of \code{$Z'$-explorer} (at large $g_{BL}$, where the $\Zp$ is too wide)
were drawn as allowed and chose the range so that every point has one. \hm{} now draws such points as a zone of
their own. \hm{} draws figures the same way
every time and exports, next to them, the data and a short script. The agent then edits the script to add what
helps a reader (names of regions, a box with the fixed parameters, a marker, line styles), but it may not touch the
data: every line, region and point comes from \hm and the agent lists what it added so that you can keep or drop
each element. The agent also delimited the result honestly: the frame stops at $g_{BL} = 0.48$ because \code{$Z'$-explorer}
gives no verdict when $\Gamma/M > 5\,\%$ and at 5.3~TeV because its dilepton limits end at 5.4~TeV, so nothing
outside the frame should be read as allowed; the cross sections are at leading order and without interference with
Drell--Yan; 34\,\% of the width goes into $\nu\nu$ and $NN$, for which no search is applied; and the convention for
$g_{BL}$ ($B-L$ or $(B-L)/2$) changes the vertical axis by a factor of two. It also gave the commands for the
loop-corrected cross-check ($M_{Z'} = 3.84$~TeV, still excluded with $S = 9.2$).\footnote{At the benchmark the $b\bar b$ search was
reported right at its limit ($S = 0.996$). Since this session, \hm{} flags that the $jj$ and $b\bar b$ limits used by
\code{$Z'$-explorer}~2.0 include acceptance and $b$-tagging efficiencies that the comparison does not, so that $S$ is
overestimated in those channels (limitation \texttt{zprime.dijet\_acceptance}). The edge of
\cref{fig:ex3} is set by the dilepton searches and is not affected.} The commands:

\begin{reproduce}
hepmate models/bl.yaml\\
hepmate all models/bl.yaml --only sarah,spheno,zprime\\
hepmate profile models/bl.yaml --likelihood user --label zp1\\
hepmate plot models/bl.yaml --figures\\
cd exchange \&\& python bl\_zprime\_plane.py \quad\textrm{\# the version with the agent's annotations}
\end{reproduce}

\subsection{Example 4: when the checks say no}
\label{sec:ex4}

\begin{exampleheader}{4}{Leptons of a fourth generation}{3 min}
\htool{checks}
\end{exampleheader}

\begin{you}
Extend the SM with a fourth generation of leptons only: a lepton doublet, a charged lepton singlet and a right-handed
neutrino, with the usual SM charges, so that both new leptons get Dirac masses from the Higgs. Take $m_{\tau'} =
200$~GeV and $m_{\nu'} = 150$~GeV, with no mixing with the other generations. How do they change $h\to\gamma\gamma$
and the Higgs signal strengths?
\end{you}

\noindent
\textbf{The model.} A fourth generation of leptons only (for fourth generations see, e.g.,
ref.~\cite{Frampton:1999xi}): the SM plus $L_4 \sim (\mathbf 1, \mathbf 2, -\tfrac12)$, $e^c_4 \sim (\mathbf 1, \mathbf 1,
1)$ and $N^c_4 \sim (\mathbf 1, \mathbf 1, 0)$, with $-\mathcal L \supset y_{\tau'}\, e^c_4 (L_4 \cdot H^\dagger) +
y_{\nu'}\, N^c_4 (L_4\cdot H) + \text{h.c.}$ The agent added a global $U(1)$ fourth-lepton number, under which $L_4$
has charge $+1$ and $e^c_4$, $N^c_4$ have charge $-1$, to forbid the mixing and a Majorana mass for $N^c_4$.

\noindent
\textbf{What the agent did.} It said at the outset that a generation of leptons alone is likely to be anomalous,
wrote the model and ran the checks and stopped:

\begin{agent}
I stopped before computing $h\to\gamma\gamma$ or the signal strengths, because this model is inconsistent as
specified. Its gauge anomalies don't cancel, so there are no reliable predictions to quote. I haven't run \code{SARAH},
\code{SPheno} or \code{HiggsTools}.

\smallskip
\begin{tabular}{@{}lll@{}}
$SU(2)^2\, U(1)_Y$ & $-1/4$ & \ding{55}\\
$U(1)_Y^3$ & $3/4$ & \ding{55}\\
Witten $SU(2)$ & 13 left-handed doublets (odd) & \ding{55}\\
$SU(3)^3$, $SU(3)^2\, U(1)_Y$, grav$^2\, U(1)_Y$ & 0 & \ding{51}\\
\end{tabular}

\smallskip
In the SM, each generation's leptons cancel against its quarks. Here nothing cancels the new doublet and charged
singlet. [\dots] Ways to make it consistent: 1.~Add mirror leptons [\dots] 2.~Add a fourth generation of quarks: this
cancels the anomalies as in the SM. However, the new quarks also enter gluon fusion, so all the signal strengths
change, not just $h\to\gamma\gamma$. [\dots] 3.~Keep your leptons only: treat the model as the low-energy part of a
larger theory whose other fields are neglected. I could make a one-loop estimate of $\Gamma(h\to\gamma\gamma)$ and
the signal strengths with \texttt{hepmate calc}. It would be my estimate, not a prediction of the chain, and it would
leave out whatever cancels the anomalies. [\dots] Which option do you want: 1 (and which version), 2 or 3? [\dots]
\end{agent}

\noindent
\textbf{What to notice.} This is the session in which nothing was computed and it is the one we find most
reassuring. A language model asked for $h\to\gamma\gamma$ will happily produce a number. With \hm{}, the agent
ran the checks first, reported the three anomalies with their values, explained them, offered three ways out,
including its own estimate as an \emph{option} clearly labeled as such and asked. When we declined, it listed the
two commands it had run and said explicitly that the explanation and the suggested fixes were its own reasoning, not
results of \hm.

\section{Validation}
\label{sec:validation}

An agent can only be as reliable as the tools it drives. Every step of \hm{} has therefore been compared with an
independent result. The full record, with versions and dates, is in \cmd{docs/validation.md}. The reference case is
the Scotogenic model~\cite{Tao:1996vb,Ma:2006km} with $M_{N} = 1, 2, 3$~TeV and $m_\eta \approx 5$~TeV, for which \hm's chain, a \code{SARAH}
implementation written by hand, analytic one-loop formulas and the EFT codes can all be compared at the same point.
\Cref{tab:validation} summarizes the comparisons.

\begin{table}[t]
\centering
\small
\caption{Validation of each step of \hm. ``Hand-made'' is an independent \code{SARAH} implementation of the same model.
The ratios of the EFT results to the fixed-order one-loop result are explained by the renormalization-group running
between the matching scale and $m_\ell$, which the EFT codes resum.}
\label{tab:validation}
\begin{tabularx}{\textwidth}{@{}p{3.1cm}Xp{3.6cm}p{3.2cm}@{}}
\toprule
Step & Quantity & Reference & Result\\
\midrule
\code{SARAH} $\to$ \code{SPheno} $\to$ \code{micrOMEGAs} & $\Omega h^2$, $x_f$, masses, events (16 numbers) & hand-made implementation &
all within 2\,\% (largest 0.5\,\%)\\
\code{SARAH} $\to$ \code{SPheno} $\to$ \code{micrOMEGAs} & $\sigma_{\rm SI}(p)$ of a real scalar singlet, $M_S = 1$~TeV, $\lambda_{HS} =
0.3$ & \code{micrOMEGAs}' own model & 0.03\,\%\\
\code{SPheno} & BR($\mu\to e\gamma$), BR($\tau\to\ell\gamma$) & analytic one loop~\cite{Toma:2013zsa} & 1.00--1.03\\
\code{Matchete} & $m_\nu$ from the Weinberg operator & analytic one loop & signs and phases agree ($4.5\times10^{-16}$)\\
\code{Matchete} & $C_{lq}^{(1,3)}$ of a scalar leptoquark, $C_{Hl}^{(1,3)}$ of a vector-like lepton & tree-level matching &
0.997--1.022 (one-loop parts)\\
\code{DsixTools} & BR($\mu\to e\gamma$) without SMEFT running & analytic one loop & agrees\\
\code{flavio} (\code{DsixTools} runner) & six LFV modes and CR($\mu\to e$) & runner \code{wilson}; analytic one loop & 1.016--1.047 of
\code{wilson}; 0.83--0.87 of analytic\\
\code{smelli} & $\Delta\log L$ for lepton-only coefficients & other sectors $\approx 0$ & consistent\\
\code{SARAH} generator & \code{SARAH} models from YAML & hand-made \code{SARAH} models (Scotogenic, two other models), tree-level
validation of large multiplets & equivalent\\
\code{MadGraph} & $\sigma(pp\to\eta_R\eta^+)$ at 13~TeV & none (regression value) & ---\\
\bottomrule
\end{tabularx}
\end{table}

\paragraph{Lepton flavor violation: three independent calculations.} \Cref{tab:lfv} compares, at the same point,
\code{SPheno} (the full theory at one loop, without running, with the observables of \code{FlavorKit}~\cite{Porod:2014xia}), \code{flavio} with the coefficients of \code{Matchete} run with \code{DsixTools}
and the analytic one-loop formulas of ref.~\cite{Toma:2013zsa}. \code{SPheno} reproduces the analytic radiative decays to a
few percent. The EFT results lie 13--17\,\% below: the renormalization-group running between 5~TeV and $m_\ell$,
which the EFT codes resum and a fixed-order calculation does not, explains the difference and the two EFT runners,
\code{DsixTools} and \code{wilson}, agree within 5\,\%. For the three-body decays $\ell\to3\ell'$, \hm{} takes the
values of the EFT chain rather than those of \code{SPheno}, for the reason given in its list of known limitations
(\texttt{spheno.lto3l}), and \cref{tab:lfv} shows only the former.

\begin{table}[t]
\centering
\small
\caption{Lepton flavor violation at the Scotogenic validation point: the analytic one-loop
result~\cite{Toma:2013zsa}, \code{SPheno} and \code{flavio} with the runner \code{DsixTools}. For $\ell\to3\ell'$, \hm{} uses
the EFT result (see text).}
\label{tab:lfv}
\begin{tabular}{@{}lccccc@{}}
\toprule
Observable & Analytic & \code{SPheno} & \code{flavio} & \code{SPheno} / analytic & \code{flavio} / analytic\\
\midrule
BR($\mu\to e\gamma$) & $1.570\times10^{-13}$ & $1.577\times10^{-13}$ & $1.332\times10^{-13}$ & 1.00 & 0.85\\
BR($\tau\to\mu\gamma$) & $2.617\times10^{-12}$ & $2.692\times10^{-12}$ & $2.289\times10^{-12}$ & 1.03 & 0.87\\
BR($\tau\to e\gamma$) & $4.238\times10^{-13}$ & $4.239\times10^{-13}$ & $3.647\times10^{-13}$ & 1.00 & 0.86\\
BR($\mu\to3e$) & $1.376\times10^{-15}$ & --- & $1.147\times10^{-15}$ & --- & 0.83\\
BR($\tau\to3\mu$) & $1.274\times10^{-13}$ & --- & $1.112\times10^{-13}$ & --- & 0.87\\
BR($\tau\to3e$) & $5.26\times10^{-15}$ & --- & $4.483\times10^{-15}$ & --- & 0.85\\
\bottomrule
\end{tabular}
\end{table}

\paragraph{A battery of textbook models.} To exercise every path of the generator, nine textbook models were run
through the real programs: a scalar singlet~\cite{Silveira:1985rk,McDonald:1993ex,Burgess:2000yq}, the inert
doublet~\cite{Deshpande:1977rw}, two-Higgs-doublet models~\cite{Lee:1973iz} of type I (with $\tan\beta$ as input)
and type II (with VEVs as input), the type-II
seesaw~\cite{Magg:1980ut,Schechter:1980gr,Lazarides:1980nt,Mohapatra:1980yp}, a $B-L$
model~\cite{Davidson:1978pm,Mohapatra:1980qe,Marshak:1979fm}, a vector-like
lepton~\cite{Langacker:1988ur,delAguila:2008pw}, a scalar leptoquark~\cite{Buchmuller:1986zs} and the Zee
model~\cite{Zee:1980ai}. All of them compile and run, the SM inputs are reproduced in every spectrum
and the physics checks pass (for example, the relic density and \code{HiggsSignals} for the singlet, the neutrino masses of
the seesaw and of the Zee model and the Wilson coefficients of the leptoquark and the vector-like lepton against
tree-level matching). Most of the problems found on the way were silent ones, a wrong number with no error message
and each became a fix in the generator, a check, or an entry in the registry of known limitations.

\paragraph{Versions and reproducibility.} The reference model was rerun with the versions of \cref{tab:versions}
(\code{SARAH} 4.15.5, \code{SPheno} 4.0.8, \code{MadGraph} 3.8.1) in a new work folder. The spectrum, the LFV rates and the relic
density agreed with the earlier, validated versions to the digits printed and the \code{MadGraph} cross section within its
statistical error. \cmd{hepmate selftest --full} repeats the EFT part of the reference in about a
minute and nearly 1000 automated tests, with programs replaced by fakes where needed, check \hm's own code.

\paragraph{The agent.} The language model is validated differently, by what it is allowed to do. The rules of
\cref{sec:rails} keep it away from numbers; the aptitude test measures how well a given model follows them; and the
traces of the sessions of \cref{sec:examples}, in which every number quoted by the agent can be found in a result
file, are public (\href{https://doi.org/10.5281/zenodo.25375298}{doi:10.5281/zenodo.25375298}).

\section{Limitations and outlook}
\label{sec:outlook}

\hm{} is young and some limitations should be stated plainly.

\begin{itemize}[leftmargin=*,itemsep=2pt]
\item \textbf{The agent can still be wrong.} The rules make it much less likely that a number comes from the
  language model and the records make it visible when one does, but an agent can still choose a convention you did
  not intend, misread a question or overstate a conclusion. \hm{} is a companion, not a referee: the physics
  decisions and the final check remain yours and the agent's list of choices and the reproduction commands are
  there to make that check quick.
\item \textbf{Cost and speed.} The best results were obtained with a frontier model in the cloud. Local models
  keep everything on your computer, but are slow without a GPU and follow the rules less reliably. The aptitude
  test helps to choose.
\item \textbf{Coverage.} The chain covers the most common tasks of BSM phenomenology, but not all of them: there is
  no interface yet to recasting tools, vacuum stability codes or other spectrum generators and the scanning methods
  are simpler than those of dedicated scanners such as \code{BSMArt}. The model format covers renormalizable models with
  $SU(N)$ and $U(1)$ gauge groups, discrete and continuous global symmetries and fields in arbitrary
  representations. Some cases (for example, CP violation in the scalar sector, or the automatic rotation of
  heavy--light mass mixing in the EFT chain) are not covered yet.
\item \textbf{The programs have their own limitations.} \hm{} records 38 known limitations of the programs it
  drives and makes the agent report them, but it cannot remove them.
\end{itemize}

\noindent
The structure of \hm{} makes it easy to grow: a new program is a new step with a driver, a summary, its known
limitations and its documentation, and the agent learns to use it from the documentation. The following
extensions are planned for the versions after 1.0.

\begin{itemize}[leftmargin=*,itemsep=2pt]
\item \textbf{Neutrino data by construction.} In a model with Majorana neutrinos, a scan should visit only points
  that reproduce the measured neutrino masses and mixing angles. \hm{} will do this with the master
  parametrization~\cite{Cordero-Carrion:2018xre,Cordero-Carrion:2019qtu}, the general solution for the Yukawa
  couplings of any Majorana neutrino mass model, which contains the Casas--Ibarra parametrization~\cite{Casas:2001sr}
  as a special case. The matrix that multiplies the Yukawa couplings in the neutrino mass matrix will be read from the
  coefficient of the Weinberg operator that \code{Matchete} computes, so that it is available for every model that
  \code{Matchete} matches at tree level or at one loop, and the free matrices of the general solution will become the
  parameters of the scan. Today the neutrino data enter a scan or a fit as data of the user in the likelihood.
\item \textbf{Charged fermion masses and mixings.} When the SM quarks mix with vector-like quarks, \code{SPheno}
  reproduces the quark masses but not necessarily the CKM matrix. \hm{} checks it and warns. Fixing the Yukawa
  couplings so that masses and mixings are reproduced by construction, for quarks and charged leptons, is planned
  together with the previous item.
\item \textbf{Current versions of \code{micrOMEGAs}.} \code{SARAH} writes drivers for \code{micrOMEGAs}~5 only. A
  driver of \hm's own for the current versions~\cite{Alguero:2023zol}, which also handle several dark matter
  components, will remove this restriction.
\item \textbf{Large multiplets from \code{GroupMath}.} The invariant contractions of large multiplets (a scalar
  7-plet or a fermion 5-plet, for example) are written by hand in the YAML today. They will be generated with
  \code{GroupMath}, once the change between its basis of each representation and that of \code{SARAH} is in place.
\item \textbf{Heavy--light mass mixing in the EFT chain.} A gauge-invariant mass term between a heavy fermion and an
  SM fermion, such as $e^c E$ in Example~2 (which the agent removed by a choice of basis), must vanish in the EFT chain today, because \code{Matchete} needs
  fields with definite masses in the unbroken phase. A rotation of the fields with the same quantum numbers at every
  point will remove this restriction.
\item \textbf{Symmetry-breaking terms and effective operators.} Soft terms that break a global symmetry on purpose
  (a mass for a majoron, for example) and operators of higher dimension, with a clear message when a program of the
  chain cannot take them.
\item \textbf{Hadronic $\Zp$ searches.} Applying the acceptance and the $b$-tagging efficiency of the $jj$ and
  $b\bar b$ searches, so that these channels of \code{$Z'$-explorer} can also set limits.
\end{itemize}

\noindent
Further codes are natural additions: collider recasting with \code{SModelS}~\cite{Kraml:2013mwa} or
\code{CheckMATE}~\cite{Drees:2013wra} and the stability of the vacuum with \code{Vevacious}~\cite{Camargo-Molina:2013qva}.
Markov-chain and nested sampling are under consideration. Until they arrive, a model prepared and checked with \hm{}
can be scanned with a dedicated tool such as \code{BSMArt}. Finally, a growing gallery of worked examples will show
the agent, and the user, more of what can be done.

\section{Summary}
\label{sec:summary}

\hm{} lets you do BSM phenomenology by asking questions. An AI agent writes the model in a single YAML file and
decides what to run; \hm{} checks the model before anything else and drives \code{SARAH}, \code{SPheno}, \code{micrOMEGAs}, \code{HiggsTools},
\code{$Z'$-explorer}, \code{MadGraph}, \code{Matchete}, \code{DsixTools}, \code{flavio}, \code{smelli}, \code{Sym2Int} and \code{GroupMath} with it. The agent is creative;
\hm{} is deterministic. Every number comes from the programs, every run is recorded and every session can end with
the commands that reproduce it. The four sessions of \cref{sec:examples}, from dark matter to a global fit, from LHC
searches to a figure ready for a paper and to a model stopped by its anomalies before any program ran, show what
this looks like in practice. Each step of the chain has been compared with independent codes or analytic results
(\cref{sec:validation}), and the known limitations of the programs are reported to the user with every result they
affect.

\hm{} is free software under the MIT license, available at \repo{} and archived on Zenodo. It installs with one
command and comes with a complete manual. Its scope will keep growing with the extensions of \cref{sec:outlook}
and, we hope, with the feedback of its users. Our aim is simple: to leave the bookkeeping to the machine, so that
physicists can spend their time on the physics.

\section*{Acknowledgments}
We thank Salvador Centelles Chuli\'a and Agnese Tolino for testing \hm{} as beta testers.

This work made extensive use of Claude, the AI model of Anthropic, through \code{Claude Code} and the Claude app. Claude
wrote most of the code, the tests and the documentation of \hm{}, working through pull requests on the code
repository, under the direction of the author, who designed the tool, took the design decisions, tested every change
with the real physics programs and reviewed it before merging it. Claude also prepared a first draft of this paper,
which the author revised. The four sessions of \cref{sec:examples} were run with \code{Claude Code} and Claude Opus 5.5, as
described there. As in any use of \hm, every physics result quoted in this paper comes from the programs, not from
the language model.

{\sloppy A.V. acknowledges financial support from the Spanish grants PID2023-147306NB-I00, CNS2024-154524 and
CEX2023-001292-S (MICIU/\allowbreak AEI/\allowbreak 10.13039/\allowbreak 501100011033).\par}

\bibliographystyle{hepmate}
\bibliography{refs}

\end{document}

%% file: figures/workflow.tex
\begin{tikzpicture}[
  font=\sffamily\small,
  box/.style={draw, rounded corners=3pt, align=center, minimum height=1.3cm, text width=3.0cm, line width=0.6pt},
  arr/.style={-{Stealth[length=2.6mm]}, line width=0.8pt},
  lab/.style={font=\sffamily\scriptsize, text=hmgrey, align=center}]
  \fill[hmorange!7, rounded corners=6pt] (-1.8,-3.45) rectangle (5.9,1.45);
  \fill[hmnavy!6, rounded corners=6pt] (6.1,-3.45) rectangle (13.75,1.45);
  \node[font=\sffamily\bfseries\footnotesize, text=hmorange, anchor=north west] at (-1.7,1.4)
       {creative, non-deterministic};
  \node[font=\sffamily\bfseries\footnotesize, text=hmnavy, anchor=south east] at (13.65,-3.4)
       {deterministic and reproducible};
  \node[box, draw=hmnavy, fill=white] (q) at (0,0) {\textbf{You}\\ a question\\ in plain words};
  \node[box, draw=hmorange, fill=hmorange!14] (a) at (3.85,0) {\textbf{AI agent}\\ writes the YAML,\\ chooses commands};
  \node[box, draw=hmnavy, fill=hmnavy!14] (h) at (8.2,0) {\textbf{HEPmate}\\ checks, programs,\\ records};
  \node[box, draw=hmnavy, fill=white] (r) at (11.9,0) {\textbf{Results}\\ numbers, tables,\\ figures};
  \node[box, draw=hmorange, fill=white, text width=3.6cm, minimum height=1.6cm] (ans) at (3.85,-2.1)
       {\textbf{Answer}\\ results, caveats, the choices made\\ and the commands that reproduce it};
  \draw[arr, hmnavy] (q) -- (a);
  \draw[arr, hmnavy] (a) -- node[lab, above=2pt, pos=0.5] {commands} (h);
  \draw[arr, hmnavy] (h) -- (r);
  \draw[arr, hmnavy] (r.north) -- ++(0,0.42) -| node[lab, above, pos=0.25] {JSON results} ([xshift=6mm]a.north);
  \draw[arr, hmorange] (a) -- (ans);
  \draw[arr, hmnavy, dashed] (ans.east) -| node[lab, right=2pt, pos=0.72] {same YAML\\ + same versions\\ $\Rightarrow$ same numbers} (h.south);
\end{tikzpicture}

%% file: figures/tools.tex
\begin{tikzpicture}[
  font=\sffamily\footnotesize,
  prog/.style={draw=hmnavy, fill=hmnavy!7, rounded corners=3pt, align=center, minimum height=0.82cm,
               text width=2.7cm, inner sep=2pt, line width=0.6pt},
  mprog/.style={prog, draw=hmorange, fill=hmorange!13},
  core/.style={draw=hmnavy, fill=hmnavy, text=white, rounded corners=3pt, align=center, inner sep=4pt,
               text width=2.45cm, line width=0.6pt},
  arr/.style={-{Stealth[length=2.2mm]}, line width=0.7pt, hmnavy},
  aux/.style={-{Stealth[length=2.2mm]}, line width=0.6pt, hmgrey, dashed},
  note/.style={font=\sffamily\scriptsize, text=hmgrey, align=center, fill=white, inner sep=1pt},
  sub/.style={font=\sffamily\scriptsize}]
  \def\sub{\scriptsize}
  \fill[hmnavy!4, rounded corners=8pt] (1.45,-3.45) rectangle (18.5,5.85);
  \node[anchor=north west, font=\sffamily\bfseries\footnotesize, text=hmnavy] at (1.6,5.78)
       {HEPmate: deterministic, every run recorded};
  \node[draw=hmorange, fill=hmorange!14, rounded corners=4pt, minimum height=0.85cm, minimum width=20.2cm,
        align=center] (agent) at (8.4,7.0)
       {\textbf{AI agent}\quad Claude Code \,$\cdot$\, Codex \,$\cdot$\, the HEPmate app with any language model, in the cloud or local};
  \node[core] (yaml) at (-0.3,1.0) {\textbf{model.yaml}\\[1pt] {\scriptsize one file per model}};
  \node[core, text width=2.55cm] (checks) at (3.0,1.0)
       {\textbf{checks}\\[1pt] {\scriptsize anomalies, invariance, completeness, potential, $\nu$ masses, dark sectors}};
  \node[mprog] (sarah) at (6.3,2.85) {\textbf{SARAH}\\ \sub model generator};
  \node[prog]  (spheno) at (9.9,2.85) {\textbf{SPheno}\\ \sub spectrum, decays};
  \node[prog]  (mo) at (13.5,4.35) {\textbf{micrOMEGAs}\\ \sub relic density, DD};
  \node[prog]  (ht) at (13.5,3.35) {\textbf{HiggsTools}\\ \sub HiggsBounds/Signals};
  \node[prog]  (zp) at (13.5,2.35) {\textbf{$Z'$-explorer}\\ \sub LHC $Z'$ searches};
  \node[prog]  (mg) at (13.5,1.35) {\textbf{MadGraph}\\ \sub cross sections};
  \node[mprog] (match) at (6.3,-0.3) {\textbf{Matchete}\\ \sub one-loop matching};
  \node[mprog] (dsix) at (9.9,-0.3) {\textbf{DsixTools}\\ \sub running, matching};
  \node[prog]  (flavio) at (13.5,-0.3) {\textbf{flavio}\\ \sub observables};
  \node[prog]  (wilson) at (9.9,-1.45) {\textbf{wilson}\\ \sub alternative runner};
  \node[prog]  (smelli) at (13.5,-1.45) {\textbf{smelli}\\ \sub global likelihood};
  \node[mprog] (sym) at (6.3,-2.6) {\textbf{Sym2Int + GroupMath}\\ \sub allowed operators};
  \node[draw=hmgrey, fill=white, rounded corners=3pt, text width=2.55cm, align=center, inner sep=5pt]
      (util) at (16.85,1.45)
      {\textbf{around the chain}\\[4pt] \sub scan, fit, profile\\[3pt] \sub plot\\[3pt] \sub status, records\\[3pt] \sub calc\\[3pt] \sub cite (INSPIRE)\\[3pt] \sub get, doctor};
  \draw[arr] (yaml) -- (checks);
  \draw[line width=0.7pt, hmnavy] (checks.east) -- (4.6,1.0);
  \draw[line width=0.7pt, hmnavy] (4.6,2.85) -- (4.6,-2.6);
  \draw[arr] (4.6,2.85) -- (sarah.west);
  \draw[arr] (4.6,-0.3) -- (match.west);
  \draw[arr] (4.6,-2.6) -- (sym.west);
  \draw[arr] (sarah) -- node[note, above=3pt] {SPheno code} (spheno);
  \draw[line width=0.7pt, hmnavy] (spheno.east) -- (11.7,2.85);
  \draw[line width=0.7pt, hmnavy] (11.7,4.35) -- (11.7,1.35);
  \foreach \t in {mo,ht,zp,mg} { \draw[arr] (11.7,0 |- \t.west) -- (\t.west); }
  \draw[aux] (sarah.north) |- node[note, pos=0.75] {CalcHEP files} (mo.north |- 0,5.2) -- (mo.north);
  \draw[aux] (sarah.south) |- node[note, pos=0.75] {UFO model} (mg.south |- 0,0.55) -- (mg.south);
  \draw[arr] (match) -- node[note, above=3pt] {SMEFT} (dsix);
  \draw[arr] (dsix) -- node[note, above=3pt] {LEFT} (flavio);
  \draw[arr] (match.south) |- (wilson.west);
  \draw[arr] (wilson) -- (smelli);
  \draw[aux] (wilson.north east) -- node[note, right=1pt, pos=0.45] {or} (flavio.south west);
  \draw[arr, hmorange, line width=0.9pt] (agent.south -| yaml.north) -- node[note, right=2pt, text=hmorange, fill=none] {writes} (yaml.north);
  \draw[hmorange, line width=0.9pt, {Stealth[length=2.6mm]}-{Stealth[length=2.6mm]}] (agent.south -| 9.9,0) -- node[note, right=3pt, text=hmorange, fill=none, align=left] {\texttt{hepmate} commands\\ $\leftarrow$ JSON results} (9.9,5.85);
  \node[draw=hmorange, fill=hmorange!13, rounded corners=2pt, minimum width=0.55cm, minimum height=0.32cm] (l1) at (-0.75,-1.6) {};
  \node[anchor=west, font=\sffamily\scriptsize] at (l1.east) {needs Mathematica};
  \node[draw=hmnavy, fill=hmnavy!7, rounded corners=2pt, minimum width=0.55cm, minimum height=0.32cm] (l2) at (-0.75,-2.15) {};
  \node[anchor=west, font=\sffamily\scriptsize] at (l2.east) {Fortran, C/C++, Python};
  \draw[aux] (-1.05,-2.7) -- (-0.45,-2.7);
  \node[anchor=west, font=\sffamily\scriptsize] at (-0.45,-2.7) {other input};
\end{tikzpicture}

%% file: hepmate.bbl
\begin{thebibliography}{84}
\providecommand{\natexlab}[1]{#1}
\providecommand{\url}[1]{\texttt{#1}}
\expandafter\ifx\csname urlstyle\endcsname\relax
  \providecommand{\doi}[1]{doi: #1}\else
  \providecommand{\doi}{doi: \begingroup \urlstyle{rm}\Url}\fi

\bibitem[Staub(2014)]{Staub:2013tta}
Florian Staub.
\newblock {SARAH 4: A tool for (not only SUSY) model builders}.
\newblock \href{https://doi.org/10.1016/j.cpc.2014.02.018}{\emph{Comput. Phys.
  Commun.} \textbf{185} (2014) 1773},
  \href{https://arxiv.org/abs/1309.7223}{arXiv:1309.7223} [hep-ph].

\bibitem[Staub(2011)]{Staub:2010jh}
Florian Staub.
\newblock {Automatic Calculation of supersymmetric Renormalization Group
  Equations and Self Energies}.
\newblock \href{https://doi.org/10.1016/j.cpc.2010.11.030}{\emph{Comput. Phys.
  Commun.} \textbf{182} (2011) 808},
  \href{https://arxiv.org/abs/1002.0840}{arXiv:1002.0840} [hep-ph].

\bibitem[Porod(2003)]{Porod:2003um}
Werner Porod.
\newblock {SPheno, a program for calculating supersymmetric spectra, SUSY
  particle decays and SUSY particle production at e+ e- colliders}.
\newblock \href{https://doi.org/10.1016/S0010-4655(03)00222-4}{\emph{Comput.
  Phys. Commun.} \textbf{153} (2003) 275},
  \href{https://arxiv.org/abs/hep-ph/0301101}{arXiv:hep-ph/0301101}.

\bibitem[Porod and Staub(2012)]{Porod:2011nf}
Werner Porod and Florian Staub.
\newblock {SPheno 3.1: Extensions including flavour, CP-phases and models
  beyond the MSSM}.
\newblock \href{https://doi.org/10.1016/j.cpc.2012.05.021}{\emph{Comput. Phys.
  Commun.} \textbf{183} (2012) 2458},
  \href{https://arxiv.org/abs/1104.1573}{arXiv:1104.1573} [hep-ph].

\bibitem[Goodsell et~al.(2015{\natexlab{a}})Goodsell, Nickel, and
  Staub]{Goodsell:2014bna}
Mark~D. Goodsell, Kilian Nickel, and Florian Staub.
\newblock {Two-Loop Higgs mass calculations in supersymmetric models beyond the
  MSSM with SARAH and SPheno}.
\newblock \href{https://doi.org/10.1140/epjc/s10052-014-3247-y}{\emph{Eur.
  Phys. J. C} \textbf{75} (2015) 32},
  \href{https://arxiv.org/abs/1411.0675}{arXiv:1411.0675} [hep-ph].

\bibitem[Goodsell et~al.(2015{\natexlab{b}})Goodsell, Nickel, and
  Staub]{Goodsell:2015ira}
M.~Goodsell, K.~Nickel, and F.~Staub.
\newblock {Generic two-loop Higgs mass calculation from a diagrammatic
  approach}.
\newblock \href{https://doi.org/10.1140/epjc/s10052-015-3494-6}{\emph{Eur.
  Phys. J. C} \textbf{75} (2015) 290},
  \href{https://arxiv.org/abs/1503.03098}{arXiv:1503.03098} [hep-ph].

\bibitem[Porod et~al.(2014)Porod, Staub, and Vicente]{Porod:2014xia}
Werner Porod, Florian Staub, and Avelino Vicente.
\newblock {A Flavor Kit for BSM models}.
\newblock \href{https://doi.org/10.1140/epjc/s10052-014-2992-2}{\emph{Eur.
  Phys. J. C} \textbf{74} (2014) 2992},
  \href{https://arxiv.org/abs/1405.1434}{arXiv:1405.1434} [hep-ph].

\bibitem[Staub(2010)]{Staub:2009bi}
Florian Staub.
\newblock {From Superpotential to Model Files for FeynArts and
  CalcHep/CompHep}.
\newblock \href{https://doi.org/10.1016/j.cpc.2010.01.011}{\emph{Comput. Phys.
  Commun.} \textbf{181} (2010) 1077},
  \href{https://arxiv.org/abs/0909.2863}{arXiv:0909.2863} [hep-ph].

\bibitem[Belyaev et~al.(2013)Belyaev, Christensen, and Pukhov]{Belyaev:2012qa}
Alexander Belyaev, Neil~D. Christensen, and Alexander Pukhov.
\newblock {CalcHEP 3.4 for collider physics within and beyond the Standard
  Model}.
\newblock \href{https://doi.org/10.1016/j.cpc.2013.01.014}{\emph{Comput. Phys.
  Commun.} \textbf{184} (2013) 1729},
  \href{https://arxiv.org/abs/1207.6082}{arXiv:1207.6082} [hep-ph].

\bibitem[B{\'e}langer et~al.(2018)]{Belanger:2018ccd}
G.~B{\'e}langer et~al.
\newblock {micrOMEGAs5.0: Freeze-in}.
\newblock \href{https://doi.org/10.1016/j.cpc.2018.04.027}{\emph{Comput. Phys.
  Commun.} \textbf{231} (2018) 173},
  \href{https://arxiv.org/abs/1801.03509}{arXiv:1801.03509} [hep-ph].

\bibitem[B{\'e}langer et~al.(2009)B{\'e}langer, Boudjema, Pukhov, and
  Semenov]{Belanger:2008sj}
G.~B{\'e}langer, F.~Boudjema, A.~Pukhov, and A.~Semenov.
\newblock {Dark matter direct detection rate in a generic model with micrOMEGAs
  2.2}.
\newblock \href{https://doi.org/10.1016/j.cpc.2008.11.019}{\emph{Comput. Phys.
  Commun.} \textbf{180} (2009) 747},
  \href{https://arxiv.org/abs/0803.2360}{arXiv:0803.2360} [hep-ph].

\bibitem[Degrande et~al.(2012)]{Degrande:2011ua}
Celine Degrande et~al.
\newblock {UFO - The Universal FeynRules Output}.
\newblock \href{https://doi.org/10.1016/j.cpc.2012.01.022}{\emph{Comput. Phys.
  Commun.} \textbf{183} (2012) 1201},
  \href{https://arxiv.org/abs/1108.2040}{arXiv:1108.2040} [hep-ph].

\bibitem[Staub(2013)]{Staub:2012pb}
Florian Staub.
\newblock {SARAH 3.2: Dirac Gauginos, UFO output, and more}.
\newblock \href{https://doi.org/10.1016/j.cpc.2013.02.019}{\emph{Comput. Phys.
  Commun.} \textbf{184} (2013) 1792},
  \href{https://arxiv.org/abs/1207.0906}{arXiv:1207.0906} [hep-ph].

\bibitem[Alwall et~al.(2014)]{Alwall:2014hca}
J.~Alwall et~al.
\newblock {The automated computation of tree-level and next-to-leading order
  differential cross sections, and their matching to parton shower
  simulations}.
\newblock \href{https://doi.org/10.1007/JHEP07(2014)079}{\emph{JHEP}
  \textbf{07} (2014) 079},
  \href{https://arxiv.org/abs/1405.0301}{arXiv:1405.0301} [hep-ph].

\bibitem[Bahl et~al.(2023)Bahl, Biek{\"o}tter, Heinemeyer, Li, Paasch,
  Weiglein, and Wittbrodt]{Bahl:2022igd}
Henning Bahl, Thomas Biek{\"o}tter, Sven Heinemeyer, Cheng Li, Steven Paasch,
  Georg Weiglein, and Jonas Wittbrodt.
\newblock {HiggsTools: BSM scalar phenomenology with new versions of
  HiggsBounds and HiggsSignals}.
\newblock \href{https://doi.org/10.1016/j.cpc.2023.108803}{\emph{Comput. Phys.
  Commun.} \textbf{291} (2023) 108803},
  \href{https://arxiv.org/abs/2210.09332}{arXiv:2210.09332} [hep-ph].

\bibitem[Alvarez et~al.(2021)Alvarez, Est{\'e}vez, and
  Sand{\'a}~Seoane]{Alvarez:2020yim}
Ezequiel Alvarez, Mariel Est{\'e}vez, and Rosa~Mar{\'i}a Sand{\'a}~Seoane.
\newblock {Z'-explorer: A simple tool to probe Z' models against LHC data}.
\newblock \href{https://doi.org/10.1016/j.cpc.2021.108144}{\emph{Comput. Phys.
  Commun.} \textbf{269} (2021) 108144},
  \href{https://arxiv.org/abs/2005.05194}{arXiv:2005.05194} [hep-ph].

\bibitem[Mart{\'i}n~Lozano et~al.(2023)Mart{\'i}n~Lozano, Sand{\'a}~Seoane, and
  Zurita]{MartinLozano:2021fxq}
V{\'i}ctor Mart{\'i}n~Lozano, Rosa~Mar{\'i}a Sand{\'a}~Seoane, and Jose Zurita.
\newblock {Z'-explorer 2.0: Reconnoitering the dark matter landscape}.
\newblock \href{https://doi.org/10.1016/j.cpc.2023.108729}{\emph{Comput. Phys.
  Commun.} \textbf{288} (2023) 108729},
  \href{https://arxiv.org/abs/2109.13194}{arXiv:2109.13194} [hep-ph].

\bibitem[Fuentes-Mart{\'\i}n et~al.(2023)]{Fuentes-Martin:2022jrf}
Javier Fuentes-Mart{\'\i}n et~al.
\newblock {A Proof of Concept for Matchete: An Automated Tool for Matching
  Effective Theories}.
\newblock \href{https://doi.org/10.1140/epjc/s10052-023-11726-1}{\emph{Eur.
  Phys. J. C} \textbf{83} (2023) 662},
  \href{https://arxiv.org/abs/2212.04510}{arXiv:2212.04510} [hep-ph].

\bibitem[Grzadkowski et~al.(2010)]{Grzadkowski:2010es}
B.~Grzadkowski et~al.
\newblock {Dimension-Six Terms in the Standard Model Lagrangian}.
\newblock \href{https://doi.org/10.1007/JHEP10(2010)085}{\emph{JHEP}
  \textbf{10} (2010) 085},
  \href{https://arxiv.org/abs/1008.4884}{arXiv:1008.4884} [hep-ph].

\bibitem[Celis et~al.(2017)Celis, Fuentes-Mart{\'\i}n, Vicente, and
  Virto]{Celis:2017hod}
Alejandro Celis, Javier Fuentes-Mart{\'\i}n, Avelino Vicente, and Javier Virto.
\newblock {DsixTools: The Standard Model Effective Field Theory Toolkit}.
\newblock \href{https://doi.org/10.1140/epjc/s10052-017-4967-6}{\emph{Eur.
  Phys. J. C} \textbf{77} (2017) 405},
  \href{https://arxiv.org/abs/1704.04504}{arXiv:1704.04504} [hep-ph].

\bibitem[Fuentes-Mart{\'\i}n et~al.(2021)Fuentes-Mart{\'\i}n,
  Ruiz-Femen{\'\i}a, Vicente, and Virto]{Fuentes-Martin:2020zaz}
Javier Fuentes-Mart{\'\i}n, Pedro Ruiz-Femen{\'\i}a, Avelino Vicente, and
  Javier Virto.
\newblock {DsixTools 2.0: The Effective Field Theory Toolkit}.
\newblock \href{https://doi.org/10.1140/epjc/s10052-020-08778-y}{\emph{Eur.
  Phys. J. C} \textbf{81} (2021) 167},
  \href{https://arxiv.org/abs/2010.16341}{arXiv:2010.16341} [hep-ph].

\bibitem[Aebischer et~al.(2018{\natexlab{a}})Aebischer, Kumar, and
  Straub]{Aebischer:2018bkb}
Jason Aebischer, Jacky Kumar, and David~M. Straub.
\newblock {Wilson: a Python package for the running and matching of Wilson
  coefficients above and below the electroweak scale}.
\newblock \href{https://doi.org/10.1140/epjc/s10052-018-6492-7}{\emph{Eur.
  Phys. J. C} \textbf{78} (2018) 1026},
  \href{https://arxiv.org/abs/1804.05033}{arXiv:1804.05033} [hep-ph].

\bibitem[Jenkins et~al.(2013)Jenkins, Manohar, and Trott]{Jenkins:2013zja}
Elizabeth~E. Jenkins, Aneesh~V. Manohar, and Michael Trott.
\newblock {Renormalization Group Evolution of the Standard Model Dimension Six
  Operators I: Formalism and lambda Dependence}.
\newblock \href{https://doi.org/10.1007/JHEP10(2013)087}{\emph{JHEP}
  \textbf{10} (2013) 087},
  \href{https://arxiv.org/abs/1308.2627}{arXiv:1308.2627} [hep-ph].

\bibitem[Jenkins et~al.(2014)Jenkins, Manohar, and Trott]{Jenkins:2013wua}
Elizabeth~E. Jenkins, Aneesh~V. Manohar, and Michael Trott.
\newblock {Renormalization Group Evolution of the Standard Model Dimension Six
  Operators II: Yukawa Dependence}.
\newblock \href{https://doi.org/10.1007/JHEP01(2014)035}{\emph{JHEP}
  \textbf{01} (2014) 035},
  \href{https://arxiv.org/abs/1310.4838}{arXiv:1310.4838} [hep-ph].

\bibitem[Alonso et~al.(2014)Alonso, Jenkins, Manohar, and
  Trott]{Alonso:2013hga}
Rodrigo Alonso, Elizabeth~E. Jenkins, Aneesh~V. Manohar, and Michael Trott.
\newblock {Renormalization Group Evolution of the Standard Model Dimension Six
  Operators III: Gauge Coupling Dependence and Phenomenology}.
\newblock \href{https://doi.org/10.1007/JHEP04(2014)159}{\emph{JHEP}
  \textbf{04} (2014) 159},
  \href{https://arxiv.org/abs/1312.2014}{arXiv:1312.2014} [hep-ph].

\bibitem[Jenkins et~al.(2018{\natexlab{a}})Jenkins, Manohar, and
  Stoffer]{Jenkins:2017dyc}
Elizabeth~E. Jenkins, Aneesh~V. Manohar, and Peter Stoffer.
\newblock {Low-Energy Effective Field Theory below the Electroweak Scale:
  Anomalous Dimensions}.
\newblock \href{https://doi.org/10.1007/JHEP01(2018)084}{\emph{JHEP}
  \textbf{01} (2018) 084},
  \href{https://arxiv.org/abs/1711.05270}{arXiv:1711.05270} [hep-ph].
\newblock [Erratum: JHEP 12 (2023) 042].

\bibitem[Jenkins et~al.(2018{\natexlab{b}})Jenkins, Manohar, and
  Stoffer]{Jenkins:2017jig}
Elizabeth~E. Jenkins, Aneesh~V. Manohar, and Peter Stoffer.
\newblock {Low-Energy Effective Field Theory below the Electroweak Scale:
  Operators and Matching}.
\newblock \href{https://doi.org/10.1007/JHEP03(2018)016}{\emph{JHEP}
  \textbf{03} (2018) 016},
  \href{https://arxiv.org/abs/1709.04486}{arXiv:1709.04486} [hep-ph].

\bibitem[Dekens and Stoffer(2019)]{Dekens:2019ept}
Wouter Dekens and Peter Stoffer.
\newblock {Low-Energy Effective Field Theory below the Electroweak Scale:
  Matching at One Loop}.
\newblock \href{https://doi.org/10.1007/JHEP10(2019)197}{\emph{JHEP}
  \textbf{10} (2019) 197},
  \href{https://arxiv.org/abs/1908.05295}{arXiv:1908.05295} [hep-ph].
\newblock [Erratum: JHEP 11 (2022) 148].

\bibitem[Straub(2018)]{Straub:2018kue}
David~M. Straub.
\newblock {flavio: a Python package for flavour and precision phenomenology in
  the Standard Model and beyond}.
\newblock \href{https://arxiv.org/abs/1810.08132}{arXiv:1810.08132} [hep-ph].

\bibitem[Aebischer et~al.(2019)Aebischer, Kumar, Stangl, and
  Straub]{Aebischer:2018iyb}
Jason Aebischer, Jacky Kumar, Peter Stangl, and David~M. Straub.
\newblock {A Global Likelihood for Precision Constraints and Flavour
  Anomalies}.
\newblock \href{https://doi.org/10.1140/epjc/s10052-019-6977-z}{\emph{Eur.
  Phys. J. C} \textbf{79} (2019) 509},
  \href{https://arxiv.org/abs/1810.07698}{arXiv:1810.07698} [hep-ph].

\bibitem[Aebischer et~al.(2018{\natexlab{b}})]{Aebischer:2017ugx}
Jason Aebischer et~al.
\newblock {WCxf: an exchange format for Wilson coefficients beyond the Standard
  Model}.
\newblock \href{https://doi.org/10.1016/j.cpc.2018.05.022}{\emph{Comput. Phys.
  Commun.} \textbf{232} (2018) 71},
  \href{https://arxiv.org/abs/1712.05298}{arXiv:1712.05298} [hep-ph].

\bibitem[Fonseca(2017)]{Fonseca:2017lem}
Renato~M. Fonseca.
\newblock {The Sym2Int program: going from symmetries to interactions}.
\newblock \href{https://doi.org/10.1088/1742-6596/873/1/012045}{\emph{J. Phys.
  Conf. Ser.} \textbf{873} (2017) 012045},
  \href{https://arxiv.org/abs/1703.05221}{arXiv:1703.05221} [hep-ph].

\bibitem[Fonseca(2020)]{Fonseca:2019yya}
Renato~M. Fonseca.
\newblock {Enumerating the operators of an effective field theory}.
\newblock \href{https://doi.org/10.1103/PhysRevD.101.035040}{\emph{Phys. Rev.
  D} \textbf{101} (2020) 035040},
  \href{https://arxiv.org/abs/1907.12584}{arXiv:1907.12584} [hep-ph].

\bibitem[Fonseca(2021)]{Fonseca:2020vke}
Renato~M. Fonseca.
\newblock {GroupMath: A Mathematica package for group theory calculations}.
\newblock \href{https://doi.org/10.1016/j.cpc.2021.108085}{\emph{Comput. Phys.
  Commun.} \textbf{267} (2021) 108085},
  \href{https://arxiv.org/abs/2011.01764}{arXiv:2011.01764} [hep-ph].

\bibitem[Goodsell and Joury(2024)]{Goodsell:2023iac}
Mark~D. Goodsell and Ari Joury.
\newblock {BSMArt: Simple and fast parameter space scans}.
\newblock \href{https://doi.org/10.1016/j.cpc.2023.109057}{\emph{Comput. Phys.
  Commun.} \textbf{297} (2024) 109057},
  \href{https://arxiv.org/abs/2301.01154}{arXiv:2301.01154} [hep-ph].

\bibitem[Abreu~de Souza et~al.(2026)Abreu~de Souza, Castro, Crispim~Rom{\~a}o,
  Goodsell, Ibrahimov, and Porod]{deSouza:2026jww}
Fernando Abreu~de Souza, Nuno~Filipe Castro, Miguel Crispim~Rom{\~a}o, Mark~D.
  Goodsell, Farid Ibrahimov, and Werner Porod.
\newblock {BSMArt 2: simpler and faster parameter space scans}.
\newblock \href{https://arxiv.org/abs/2606.05410}{arXiv:2606.05410} [hep-ph].

\bibitem[Diefenbacher et~al.(2026)Diefenbacher, Hallin, Kasieczka, Kr{\"a}mer,
  Lauscher, and Lukas]{Diefenbacher:2025zzn}
Sascha Diefenbacher, Anna Hallin, Gregor Kasieczka, Michael Kr{\"a}mer, Anne
  Lauscher, and Tim Lukas.
\newblock {Agents of discovery}.
\newblock \href{https://doi.org/10.21468/SciPostPhys.20.3.091}{\emph{SciPost
  Phys.} \textbf{20} (2026) 091},
  \href{https://arxiv.org/abs/2509.08535}{arXiv:2509.08535} [hep-ph].

\bibitem[Gendreau-Distler et~al.(2025)Gendreau-Distler, Ho, Kim, Le~Pottier,
  Wang, and Yang]{Gendreau-Distler:2025fsj}
Eli Gendreau-Distler, Joshua Ho, Dongwon Kim, Luc~Tomas Le~Pottier, Haichen
  Wang, and Chengxi Yang.
\newblock {Automating High Energy Physics Data Analysis with LLM-Powered
  Agents}.
\newblock \href{https://arxiv.org/abs/2512.07785}{arXiv:2512.07785}
  [physics.data-an].

\bibitem[Moreno et~al.(2026)Moreno, Bright-Thonney, Novak, Garcia, and
  Harris]{Moreno:2026mqk}
Eric~A. Moreno, Samuel Bright-Thonney, Andrzej Novak, Dolores Garcia, and
  Philip Harris.
\newblock {AI Agents Can Already Autonomously Perform Experimental High Energy
  Physics}.
\newblock \href{https://arxiv.org/abs/2603.20179}{arXiv:2603.20179} [hep-ex].

\bibitem[Gao et~al.(2026)Gao, Jiang, Fu, Levin, Li, and Kenzie]{Gao:2026pin}
Tianqi Gao, Ruobing Jiang, Dawei Fu, Andrew~Michael Levin, Qiang Li, and
  Matthew Kenzie.
\newblock {Towards AI-Agent-Accelerated Research in High-Energy Physics: A Case
  Study in Monte Carlo Analysis}.
\newblock \href{https://arxiv.org/abs/2611.03373}{arXiv:2611.03373} [hep-ph].

\bibitem[Menzo et~al.(2025)Menzo, Roman, Gleyzer, Matchev, Fleming, H{\"o}che,
  Mrenna, and Shyamsundar]{Menzo:2025cim}
Tony Menzo, Alexander Roman, Sergei Gleyzer, Konstantin Matchev, George~T.
  Fleming, Stefan H{\"o}che, Stephen Mrenna, and Prasanth Shyamsundar.
\newblock {HEPTAPOD: Orchestrating High Energy Physics Workflows Towards
  Autonomous Agency}.
\newblock \href{https://arxiv.org/abs/2512.15867}{arXiv:2512.15867} [hep-ph].

\bibitem[Menzo et~al.(2026)Menzo, Fleming, Matchev, Mrenna, and
  Roman]{Menzo:2026xat}
Tony Menzo, George~T. Fleming, Konstantin~T. Matchev, Stephen Mrenna, and
  Alexander Roman.
\newblock {Reining in an Agentic Harness for High Energy Physics}.
\newblock \href{https://arxiv.org/abs/2609.00107}{arXiv:2609.00107} [hep-ph].

\bibitem[Plehn et~al.(2026)Plehn, Schiller, and Schmal]{Plehn:2026gxv}
Tilman Plehn, Daniel Schiller, and Nikita Schmal.
\newblock {MadAgents}.
\newblock \href{https://doi.org/10.21468/SciPostPhysCodeb.86}{\emph{SciPost
  Phys. Codeb.} (2026) 86},
  \href{https://arxiv.org/abs/2601.21015}{arXiv:2601.21015} [hep-ph].

\bibitem[Qiu et~al.(2026)Qiu, Cai, Wei, Li, Yin, Cao, Liu, Luo, Yuan, and
  Zhu]{Qiu:2026iby}
Shi Qiu, Zeyu Cai, Jiashen Wei, Zeyu Li, Yixuan Yin, Qing-Hong Cao, Chang Liu,
  Ming-xing Luo, Xing-Bo Yuan, and Hua~Xing Zhu.
\newblock {An End-to-end Architecture for Collider Physics and Beyond}.
\newblock \href{https://arxiv.org/abs/2603.14553}{arXiv:2603.14553} [hep-ph].

\bibitem[Singh and Vempati(2026)]{Singh:2026emc}
Aadarsh Singh and Sudhir~K. Vempati.
\newblock {HEPLocalAgent 1.0: Running Collider Simulations from Plain-Language
  Requests on Your Own Computer}.
\newblock \href{https://arxiv.org/abs/2608.28244}{arXiv:2608.28244} [hep-ph].

\bibitem[Saad(2026{\natexlab{a}})]{Saad:2026pan}
Shaikh Saad.
\newblock {Large Language Model-Assisted Framework for BSM Model Building}.
\newblock \href{https://arxiv.org/abs/2606.21316}{arXiv:2606.21316} [hep-ph].

\bibitem[Agrawal et~al.(2026)Agrawal, Craig, Madden, and
  Valenzuela~Lombera]{Agrawal:2026lvg}
Prateek Agrawal, Nathaniel Craig, Amalia Madden, and I{\~n}igo
  Valenzuela~Lombera.
\newblock {The FERMIACC: Agents for Particle Theory}.
\newblock \href{https://arxiv.org/abs/2603.22538}{arXiv:2603.22538} [hep-ph].

\bibitem[Lucente et~al.(2026)Lucente, Pascoli, Sala, and
  Zandi]{Lucente:2026kgh}
Michele Lucente, Silvia Pascoli, Filippo Sala, and Matteo Zandi.
\newblock {DarkAgents: towards an agentic system for theoretical astroparticle
  physics}.
\newblock \href{https://arxiv.org/abs/2606.11157}{arXiv:2606.11157} [hep-ph].

\bibitem[Guo et~al.(2026)Guo, Wang, and Yang]{Guo:2026ifi}
Yu-Chen Guo, Jie Wang, and Ji-Chong Yang.
\newblock {SMEFT-Pheno-Agent: a natural-language-driven AI agent for
  machine-learning-assisted Standard Model Effective Field Theory
  phenomenology}.
\newblock \href{https://arxiv.org/abs/2607.22331}{arXiv:2607.22331} [hep-ph].

\bibitem[Saad(2026{\natexlab{b}})]{Saad:2026qmz}
Shaikh Saad.
\newblock {A Tool-Grounded AI Agent for Gauge Coupling Unification and Proton
  Decay}.
\newblock \href{https://arxiv.org/abs/2610.33593}{arXiv:2610.33593} [hep-ph].

\bibitem[Xiao et~al.(2026)Xiao, Yue, and Zhang]{Xiao:2026gal}
Yang Xiao, Yuanfang Yue, and Yang Zhang.
\newblock {EasyScan\_HEP 2: LLM-agent parameter-scan workflows in high energy
  physics}.
\newblock \href{https://doi.org/10.1140/epjc/s10052-026-16358-9}{\emph{Eur.
  Phys. J. C} \textbf{86} (2026) 1101},
  \href{https://arxiv.org/abs/2606.31214}{arXiv:2606.31214} [hep-ph].

\bibitem[Silveira and Zee(1985)]{Silveira:1985rk}
Vanda Silveira and A.~Zee.
\newblock {Scalar Phantoms}.
\newblock \href{https://doi.org/10.1016/0370-2693(85)90624-0}{\emph{Phys. Lett.
  B} \textbf{161} (1985) 136}.

\bibitem[McDonald(1994)]{McDonald:1993ex}
John McDonald.
\newblock {Gauge singlet scalars as cold dark matter}.
\newblock \href{https://doi.org/10.1103/PhysRevD.50.3637}{\emph{Phys. Rev. D}
  \textbf{50} (1994) 3637},
  \href{https://arxiv.org/abs/hep-ph/0702143}{arXiv:hep-ph/0702143}.

\bibitem[Burgess et~al.(2001)Burgess, Pospelov, and ter
  Veldhuis]{Burgess:2000yq}
C.~P. Burgess, Maxim Pospelov, and Tonnis ter Veldhuis.
\newblock {The Minimal model of nonbaryonic dark matter: A Singlet scalar}.
\newblock \href{https://doi.org/10.1016/S0550-3213(01)00513-2}{\emph{Nucl.
  Phys. B} \textbf{619} (2001) 709},
  \href{https://arxiv.org/abs/hep-ph/0011335}{arXiv:hep-ph/0011335}.

\bibitem[Aad et~al.(2015)]{ATLAS:2015yey}
Georges Aad et~al. [ATLAS and CMS Collaborations].
\newblock {Combined Measurement of the Higgs Boson Mass in $pp$ Collisions at
  $\sqrt{s}=7$ and 8 TeV with the ATLAS and CMS Experiments}.
\newblock \href{https://doi.org/10.1103/PhysRevLett.114.191803}{\emph{Phys.
  Rev. Lett.} \textbf{114} (2015) 191803},
  \href{https://arxiv.org/abs/1503.07589}{arXiv:1503.07589} [hep-ex].

\bibitem[Aalbers et~al.(2023)]{LZ:2022lsv}
J.~Aalbers et~al. [LZ Collaboration].
\newblock {First Dark Matter Search Results from the LUX-ZEPLIN (LZ)
  Experiment}.
\newblock \href{https://doi.org/10.1103/PhysRevLett.131.041002}{\emph{Phys.
  Rev. Lett.} \textbf{131} (2023) 041002},
  \href{https://arxiv.org/abs/2207.03764}{arXiv:2207.03764} [hep-ex].

\bibitem[Meng et~al.(2021)]{PandaX-4T:2021bab}
Yue Meng et~al. [PandaX-4T Collaboration].
\newblock {Dark Matter Search Results from the PandaX-4T Commissioning Run}.
\newblock \href{https://doi.org/10.1103/PhysRevLett.127.261802}{\emph{Phys.
  Rev. Lett.} \textbf{127} (2021) 261802},
  \href{https://arxiv.org/abs/2107.13438}{arXiv:2107.13438} [hep-ex].

\bibitem[Aprile et~al.(2018)]{XENON:2018voc}
E.~Aprile et~al. [XENON Collaboration].
\newblock {Dark Matter Search Results from a One Ton-Year Exposure of XENON1T}.
\newblock \href{https://doi.org/10.1103/PhysRevLett.121.111302}{\emph{Phys.
  Rev. Lett.} \textbf{121} (2018) 111302},
  \href{https://arxiv.org/abs/1805.12562}{arXiv:1805.12562} [astro-ph.CO].

\bibitem[Langacker and London(1988)]{Langacker:1988ur}
Paul Langacker and David London.
\newblock {Mixing Between Ordinary and Exotic Fermions}.
\newblock \href{https://doi.org/10.1103/PhysRevD.38.886}{\emph{Phys. Rev. D}
  \textbf{38} (1988) 886}.

\bibitem[del Aguila et~al.(2008)del Aguila, de~Blas, and
  P{\'e}rez-Victoria]{delAguila:2008pw}
F.~del Aguila, J.~de~Blas, and M.~P{\'e}rez-Victoria.
\newblock {Effects of new leptons in Electroweak Precision Data}.
\newblock \href{https://doi.org/10.1103/PhysRevD.78.013010}{\emph{Phys. Rev. D}
  \textbf{78} (2008) 013010},
  \href{https://arxiv.org/abs/0803.4008}{arXiv:0803.4008} [hep-ph].

\bibitem[Janot and Jadach(2020)]{Janot:2019oyi}
Patrick Janot and Stanis{\l}aw Jadach.
\newblock {Improved Bhabha cross section at LEP and the number of light
  neutrino species}.
\newblock \href{https://doi.org/10.1016/j.physletb.2020.135319}{\emph{Phys.
  Lett. B} \textbf{803} (2020) 135319},
  \href{https://arxiv.org/abs/1912.02067}{arXiv:1912.02067} [hep-ph].

\bibitem[Hardy and Towner(2015)]{Hardy:2014qxa}
J.~C. Hardy and I.~S. Towner.
\newblock {Superallowed $0^+ \to 0^+$ nuclear $\beta$ decays: 2014 critical
  survey, with precise results for $V_{ud}$ and CKM unitarity}.
\newblock \href{https://doi.org/10.1103/PhysRevC.91.025501}{\emph{Phys. Rev. C}
  \textbf{91} (2015) 025501},
  \href{https://arxiv.org/abs/1411.5987}{arXiv:1411.5987} [nucl-ex].

\bibitem[Davidson(1979)]{Davidson:1978pm}
A.~Davidson.
\newblock {$B-L$ as the fourth color within an $SU(2)_L \times U(1)_R \times
  U(1)$ model}.
\newblock \href{https://doi.org/10.1103/PhysRevD.20.776}{\emph{Phys. Rev. D}
  \textbf{20} (1979) 776}.

\bibitem[Mohapatra and Marshak(1980)]{Mohapatra:1980qe}
R.~N. Mohapatra and R.~E. Marshak.
\newblock {Local $B-L$ Symmetry of Electroweak Interactions, Majorana Neutrinos
  and Neutron Oscillations}.
\newblock \href{https://doi.org/10.1103/PhysRevLett.44.1316}{\emph{Phys. Rev.
  Lett.} \textbf{44} (1980) 1316}.
\newblock [Erratum: Phys. Rev. Lett. 44 (1980) 1644].

\bibitem[Marshak and Mohapatra(1980)]{Marshak:1979fm}
R.~E. Marshak and Rabindra~N. Mohapatra.
\newblock {Quark-Lepton Symmetry and $B-L$ as the $U(1)$ Generator of the
  Electroweak Symmetry Group}.
\newblock \href{https://doi.org/10.1016/0370-2693(80)90436-0}{\emph{Phys. Lett.
  B} \textbf{91} (1980) 222}.

\bibitem[Frampton et~al.(2000)Frampton, Hung, and Sher]{Frampton:1999xi}
Paul~H. Frampton, P.~Q. Hung, and Marc Sher.
\newblock {Quarks and leptons beyond the third generation}.
\newblock \href{https://doi.org/10.1016/S0370-1573(99)00095-2}{\emph{Phys.
  Rept.} \textbf{330} (2000) 263},
  \href{https://arxiv.org/abs/hep-ph/9903387}{arXiv:hep-ph/9903387}.

\bibitem[Tao(1996)]{Tao:1996vb}
Zhijian Tao.
\newblock {Radiative seesaw mechanism at weak scale}.
\newblock \href{https://doi.org/10.1103/PhysRevD.54.5693}{\emph{Phys. Rev. D}
  \textbf{54} (1996) 5693},
  \href{https://arxiv.org/abs/hep-ph/9603309}{arXiv:hep-ph/9603309}.

\bibitem[Ma(2006)]{Ma:2006km}
Ernest Ma.
\newblock {Verifiable radiative seesaw mechanism of neutrino mass and dark
  matter}.
\newblock \href{https://doi.org/10.1103/PhysRevD.73.077301}{\emph{Phys. Rev. D}
  \textbf{73} (2006) 077301},
  \href{https://arxiv.org/abs/hep-ph/0601225}{arXiv:hep-ph/0601225}.

\bibitem[Toma and Vicente(2014)]{Toma:2013zsa}
Takashi Toma and Avelino Vicente.
\newblock {Lepton Flavor Violation in the Scotogenic Model}.
\newblock \href{https://doi.org/10.1007/JHEP01(2014)160}{\emph{JHEP}
  \textbf{01} (2014) 160},
  \href{https://arxiv.org/abs/1312.2840}{arXiv:1312.2840} [hep-ph].

\bibitem[Deshpande and Ma(1978)]{Deshpande:1977rw}
Nilendra~G. Deshpande and Ernest Ma.
\newblock {Pattern of Symmetry Breaking with Two Higgs Doublets}.
\newblock \href{https://doi.org/10.1103/PhysRevD.18.2574}{\emph{Phys. Rev. D}
  \textbf{18} (1978) 2574}.

\bibitem[Lee(1973)]{Lee:1973iz}
T.~D. Lee.
\newblock {A Theory of Spontaneous T Violation}.
\newblock \href{https://doi.org/10.1103/PhysRevD.8.1226}{\emph{Phys. Rev. D}
  \textbf{8} (1973) 1226}.

\bibitem[Magg and Wetterich(1980)]{Magg:1980ut}
M.~Magg and C.~Wetterich.
\newblock {Neutrino Mass Problem and Gauge Hierarchy}.
\newblock \href{https://doi.org/10.1016/0370-2693(80)90825-4}{\emph{Phys. Lett.
  B} \textbf{94} (1980) 61}.

\bibitem[Schechter and Valle(1980)]{Schechter:1980gr}
J.~Schechter and J.~W.~F. Valle.
\newblock {Neutrino Masses in $SU(2) \times U(1)$ Theories}.
\newblock \href{https://doi.org/10.1103/PhysRevD.22.2227}{\emph{Phys. Rev. D}
  \textbf{22} (1980) 2227}.

\bibitem[Lazarides et~al.(1981)Lazarides, Shafi, and
  Wetterich]{Lazarides:1980nt}
George Lazarides, Q.~Shafi, and C.~Wetterich.
\newblock {Proton Lifetime and Fermion Masses in an SO(10) Model}.
\newblock \href{https://doi.org/10.1016/0550-3213(81)90354-0}{\emph{Nucl. Phys.
  B} \textbf{181} (1981) 287}.

\bibitem[Mohapatra and Senjanovi{\'c}(1981)]{Mohapatra:1980yp}
Rabindra~N. Mohapatra and Goran Senjanovi{\'c}.
\newblock {Neutrino Masses and Mixings in Gauge Models with Spontaneous Parity
  Violation}.
\newblock \href{https://doi.org/10.1103/PhysRevD.23.165}{\emph{Phys. Rev. D}
  \textbf{23} (1981) 165}.

\bibitem[Buchm{\"u}ller et~al.(1987)Buchm{\"u}ller, R{\"u}ckl, and
  Wyler]{Buchmuller:1986zs}
W.~Buchm{\"u}ller, R.~R{\"u}ckl, and D.~Wyler.
\newblock {Leptoquarks in Lepton-Quark Collisions}.
\newblock \href{https://doi.org/10.1016/0370-2693(87)90637-X}{\emph{Phys. Lett.
  B} \textbf{191} (1987) 442}.
\newblock [Erratum: Phys. Lett. B 448 (1999) 320].

\bibitem[Zee(1980)]{Zee:1980ai}
A.~Zee.
\newblock {A Theory of Lepton Number Violation, Neutrino Majorana Mass, and
  Oscillation}.
\newblock \href{https://doi.org/10.1016/0370-2693(80)90349-4}{\emph{Phys. Lett.
  B} \textbf{93} (1980) 389}.

\bibitem[Cordero-Carri{\'o}n et~al.(2019)Cordero-Carri{\'o}n, Hirsch, and
  Vicente]{Cordero-Carrion:2018xre}
Isabel Cordero-Carri{\'o}n, Martin Hirsch, and Avelino Vicente.
\newblock {Master Majorana neutrino mass parametrization}.
\newblock \href{https://doi.org/10.1103/PhysRevD.99.075019}{\emph{Phys. Rev. D}
  \textbf{99} (2019) 075019},
  \href{https://arxiv.org/abs/1812.03896}{arXiv:1812.03896} [hep-ph].

\bibitem[Cordero-Carri{\'o}n et~al.(2020)Cordero-Carri{\'o}n, Hirsch, and
  Vicente]{Cordero-Carrion:2019qtu}
Isabel Cordero-Carri{\'o}n, Martin Hirsch, and Avelino Vicente.
\newblock {General parametrization of Majorana neutrino mass models}.
\newblock \href{https://doi.org/10.1103/PhysRevD.101.075032}{\emph{Phys. Rev.
  D} \textbf{101} (2020) 075032},
  \href{https://arxiv.org/abs/1912.08858}{arXiv:1912.08858} [hep-ph].

\bibitem[Casas and Ibarra(2001)]{Casas:2001sr}
J.~A. Casas and A.~Ibarra.
\newblock {Oscillating neutrinos and $\mu \to e \gamma$}.
\newblock \href{https://doi.org/10.1016/S0550-3213(01)00475-8}{\emph{Nucl.
  Phys. B} \textbf{618} (2001) 171},
  \href{https://arxiv.org/abs/hep-ph/0103065}{arXiv:hep-ph/0103065}.

\bibitem[Alguero et~al.(2024)]{Alguero:2023zol}
G.~Alguero et~al.
\newblock {micrOMEGAs 6.0: N-component dark matter}.
\newblock \href{https://doi.org/10.1016/j.cpc.2024.109133}{\emph{Comput. Phys.
  Commun.} \textbf{299} (2024) 109133},
  \href{https://arxiv.org/abs/2312.14894}{arXiv:2312.14894} [hep-ph].

\bibitem[Kraml et~al.(2014)]{Kraml:2013mwa}
Sabine Kraml et~al.
\newblock {SModelS: a tool for interpreting simplified-model results from the
  LHC and its application to supersymmetry}.
\newblock \href{https://doi.org/10.1140/epjc/s10052-014-2868-5}{\emph{Eur.
  Phys. J. C} \textbf{74} (2014) 2868},
  \href{https://arxiv.org/abs/1312.4175}{arXiv:1312.4175} [hep-ph].

\bibitem[Drees et~al.(2015)]{Drees:2013wra}
Manuel Drees et~al.
\newblock {CheckMATE: Confronting your Favourite New Physics Model with LHC
  Data}.
\newblock \href{https://doi.org/10.1016/j.cpc.2014.10.018}{\emph{Comput. Phys.
  Commun.} \textbf{187} (2015) 227},
  \href{https://arxiv.org/abs/1312.2591}{arXiv:1312.2591} [hep-ph].

\bibitem[Camargo-Molina et~al.(2013)]{Camargo-Molina:2013qva}
J.~E. Camargo-Molina et~al.
\newblock {Vevacious: A Tool For Finding The Global Minima Of One-Loop
  Effective Potentials With Many Scalars}.
\newblock \href{https://doi.org/10.1140/epjc/s10052-013-2588-2}{\emph{Eur.
  Phys. J. C} \textbf{73} (2013) 2588},
  \href{https://arxiv.org/abs/1307.1477}{arXiv:1307.1477} [hep-ph].

\end{thebibliography}
